\documentclass[twocolumn]{aastex631}
\usepackage{amsmath}

\usepackage{xcolor}
\usepackage{pagecolor}

\newcommand{\Msun}{$M_{\rm \odot}$}

\newcommand{\yr}{{\rm yr}}

\newcommand{\modelname}[2]{$\textbf{v{#1}P{#2}}$}
\newcommand{\ModelName}[2]{\modelname{#1}{#2}}
\shorttitle{Bulge Potential and SMBH Growth in Galaxy Mergers}
\shortauthors{Yutani \& Saitoh}
\graphicspath{{./}{./}}

\begin{document}

\title{The Role of the Bulge Potential in SMBH Growth during Galaxy Mergers}

\author[0009-0008-8432-7460]{Naomichi Yutani}
\affiliation{Department of Planetology, Graduate School of Science, Kobe University 1-1 Rokkodai, Nada-ku, Kobe, Hyogo 657-8501, Japan}
\email{yutaninm@gmail.com}

\author[0000-0001-8226-4592]{Takayuki R. Saitoh}
\affiliation{Department of Planetology, Graduate School of Science, Kobe University 1-1 Rokkodai, Nada-ku, Kobe, Hyogo 657-8501, Japan}



\begin{abstract}
We performed 40 merger simulations between initially identical galaxies to examine how stellar potentials affect nuclear gas inflow and supermassive black hole (SMBH) growth, varying bulge and disk masses and initial pericentric distances at fixed initial gas mass.
After the first pericentric passage, some massive bulge models retain nuclear gas disks, whereas tidal perturbations disrupt them in massive disk models.
Later passages can drive gas from kiloparsec scales to within the 90~pc sink accretion radius.
We estimated SMBH accretion rates at 1~pc using a circumnuclear disk (CND) model in post-processing.
For all galactic potentials examined here, the median luminous AGN duty cycle tends to be highest after the second pericentric passage.
Massive bulge models have the highest median during this stage, although their duty cycle distribution overlaps with those of small bulge and massive disk models.
Small bulge models show AGN activity before the first passage, consistent with internal disk instabilities, while massive disk models show increased duty cycles after the first passage, associated with nuclear disk disruption.
SMBH growth does not increase monotonically with the bulge-to-disk mass ratio.
The median peaks at $\Delta M_{\rm BH}=2.5\times10^7\,M_\odot$ for $M_{\rm bulge}/M_{\rm disk}=2/3$, while individual SMBHs show a wide range of mass growth at $M_{\rm bulge}/M_{\rm disk}=1$. 
In the CND model, rapid gas supply raises the gas surface density and the SMBH accretion rate, potentially contributing to this scatter.
A massive bulge can therefore help SMBH growth by preserving gas for later rapid inflow, but does not always lead to greater growth.
\end{abstract}


\section{INTRODUCTION}
\label{sec:intro}

Understanding the coevolution of supermassive black holes (SMBHs) and their host bulges is essential for revealing the physical processes that regulate galaxy growth and nuclear activity.
The SMBH mass is tightly correlated with the stellar velocity dispersion (intrinsic scatter $\sim$ 0.3 dex) over more than three orders of magnitude in SMBH mass \citep{magorrian1998, ferrarese2000, marconi2003, kormendy2009, kormendy2013, mcconnell2013}.
In addition, SMBH scaling relations depend on bulge morphology. 
Classical bulges and elliptical galaxies show a tight correlation between stellar mass and SMBH mass over a wide mass range \citep[e.g.,][]{haring2004, kormendy2013}.
In contrast, pseudo-bulges, such as those seen in barred galaxies, show a different distribution \citep{kormendy2013}.
These results indicate that SMBH evolution is related to both stellar velocity dispersion and galaxy morphology.\par

One widely discussed scenario is that feedback from SMBHs regulates the growth of galaxies and SMBHs \citep{silk1998, matteo2005}. When gas accretes onto the SMBH and triggers active galactic nucleus (AGN) activity, the resulting radiation and outflows from the nucleus can drive powerful winds that expel or heat the surrounding gas \citep{fabian2012, king2015, yoshida2026}.
However, whether AGN feedback regulates bulge growth remains under debate. 
AGN feedback is sometimes thought of not only as negative feedback but also as positive feedback \citep{wagner2012, silk2013}.
Furthermore, there are observational predictions that AGN feedback may only be effective in the local region around the galactic center \citep{shin2019, lammers2023}.
Because AGN feedback is ultimately powered by mass accretion into the galactic center, we first need to clarify the relationship between SMBH accretion and the galactic gravitational potential to assess when AGN feedback becomes effective.\par

\cite{kawakatu2008} and \cite{kawakatu2020} proposed an analytical supernova (SN)-driven turbulent disk model, in which the SMBH accretion rate scales with the gas surface density in the circumnuclear disk (CND) (see Section \ref{sec:kawakatu-model} for details). 
Observations have also shown that the amount of dense molecular gas within galactic nuclei ($<100~\mathrm{pc}$) correlates with the SMBH accretion rate \citep{izumi2016}. 
These results suggest that supplying dense gas to the central $\sim$100 pc is a prerequisite for SMBH growth. 
Therefore, understanding how gas is transported from galactic scales into the central region, and how this process depends on the galactic gravitational potential, is crucial.\par

Gas transport toward galactic centers is thought to be driven mainly by two mechanisms: disk instabilities and galaxy mergers.
\cite{yutani2025} performed simulations of galactic disks and investigated the mass accretion processes in spiral galaxies with different bulge masses.
They found that dense-gas accretion into the central 100 pc occurs only in the small bulge model at a rate of $\dot{M}\sim0.2\,M_{\odot}\,\yr^{-1}$.
This is because non-axisymmetric structures, such as nuclear spiral arms, readily develop in the central region of the bulgeless galaxy.
These results suggest that SMBH growth is more easily triggered in isolated bulgeless galaxies, consistent with previous studies \citep[e.g.,][]{hopkins2010}.\par

In galaxy mergers, however, gas transport can also be driven by strong perturbations from the companion galaxy.
During the late stages, the galactic nuclei themselves collide and merge, strongly disturbing the gas distribution well within the bulge radius.
This disturbance is driven mainly by the rapid change in the gravitational potential caused by the companion galaxy, rather than by the intrinsic gravitational instability of the disk.
Thus, such angular momentum transport is a merger-specific process. 
It remains an open question whether, in merging systems, the bulge can regulate mass inflow toward the galactic nucleus in the same way as in isolated galaxies.\par

\cite{mihos1996} proposed that the bulge potential helps produce intense starbursts in the late stages of galaxy mergers.
This is because the bulge potential stabilizes the disk against gravitational instability and suppresses star formation in the early stages of galaxy mergers.
Thus, if a massive bulge protects the nuclear disk until the late stages of galaxy mergers, gas-rich collisions between galactic nuclei can occur, leading to a wet final coalescence, allowing the SMBH to grow rapidly \citep[][]{yutani2022}.
On the other hand, if there is no bulge, much of the cold gas is consumed by star formation in the early stages of galaxy mergers \citep{mihos1996}.
In this case, SMBH growth may be suppressed in the late stages of galaxy mergers. 
Galaxy mergers may therefore contribute to the coevolution of SMBHs and their host bulges, although the detailed physical mechanisms remain under debate \citep[e.g.,][]{callegari2009, hopkins2009,johansson2009,kim2011}.\par

In this study, we investigated the relationship between bulge potentials (or galaxy morphology) and SMBH evolution in galaxy mergers.
We focused on cosmic noon ($z\sim1$--3), when both star formation and SMBH growth are thought to peak \citep[e.g.,][]{heckman2014,madau2014}.
We performed coplanar galaxy merger simulations with various stellar potentials and merger orbits, and evaluated the mass accretion rate at 90 pc (for more details, see Section \ref{sec:method}).
We then estimated the SMBH accretion rate at 1 pc using the SN-driven turbulent disk model in post-processing \citep{kawakatu2020}.\par

The remainder of this paper is organized as follows.
Section \ref{sec:method} describes the simulation methods and models.
Section \ref{sec:results} summarizes our simulation results.
Section \ref{sec:bhdis} presents the evolution of the BH–BH separation.
Sections \ref{sec:tidal} and \ref{sec:tidal-response} describe the tidal structures and tidal response during galaxy mergers.
Section \ref{sec:gas-surface-density} examines the nuclear gas distributions and their dependence on the galactic potential.
Sections \ref{sec:sfr}--\ref{sec:sink_accretion} present the star formation rate (SFR), the cold dense gas fraction, and gas accretion onto sink particles during galaxy mergers.
Sections \ref{sec:lagn} and \ref{sec:SMBH-evolution} present the AGN luminosity and SMBH growth estimated with the CND model.
Section \ref{sec:discuss} discusses local ultraluminous infrared galaxies (ULIRGs) and the scope and limitations of our models.
Section \ref{sec:concl} provides conclusions.\par

\begin{deluxetable*}{lccccccccccc}
        \tablecaption{Properties of Merger Progenitors\label{tab:progen}}
        \tablewidth{0pt}
        \tablehead{
            \colhead{Model} &
            \colhead{$M_{\rm bulge}$} &
            \colhead{$R_{\rm eff, bulge}$} &
            \colhead{$M_{\rm disk}$} &
            \colhead{$M_{\rm gas}\,(f_{\rm gas})$} &
            \colhead{$m_{\rm bulge}$} &
            \colhead{$m_{\rm disk}$} &
            \colhead{$m_{\rm gas}$} &
            \colhead{$\epsilon_{gas}$} &
            \colhead{$r_{\rm acc}$} &
            \colhead{$\sigma^*_{z}$} &
            \colhead{$v_{\rm esc}^2/v_{\rm c}^2$} \\
            \colhead{} &
            \colhead{[$10^{10}\, M_\odot$]} &
            \colhead{[kpc]} &
            \colhead{[$10^{10}\, M_\odot$]} &
            \colhead{[$10^{10}\, M_\odot$]} &
            \colhead{[$10^4\, M_\odot$]} &
            \colhead{[$10^4\, M_\odot$]} &
            \colhead{[$10^4\, M_\odot$]} &
            \colhead{[pc]} &
            \colhead{[pc]} &
            \colhead{[$\rm km\,s^{-1}$]} &
            \colhead{}\\
            \colhead{\textbf{(1)}} &
            \colhead{\textbf{(2)}} &
            \colhead{\textbf{(3)}} &
            \colhead{\textbf{(4)}} &
            \colhead{\textbf{(5)}} &
            \colhead{\textbf{(6)}} &
            \colhead{\textbf{(7)}} &
            \colhead{\textbf{(8)}} &
            \colhead{\textbf{(9)}} &
            \colhead{\textbf{(10)}} &
            \colhead{\textbf{(11)}} &
            \colhead{\textbf{(12)}}
        }
        \startdata
        \multicolumn{12}{c}{\textbf{Small bulge models ($M_{\rm bulge}/M_{\rm BH}\,\leq\,200$)}}\\
        \tableline
        \textbf{v126} & 1.0 & 1.0 & 10.0 & 3.0\,(21\%) & 4.0 & 9.0 & 4.0 & 80 & 90 & 126 & 6.81  \\
        \textbf{v147} & 2.0 & 1.2 & 10.0 & 3.0\,(20\%) & 9.0 & 4.0 & 4.0 & 80 & 90 & 147 & 6.79  \\
        \tableline
        \multicolumn{12}{c}{\textbf{Massive bulge models ($M_{\rm bulge}/M_{\rm BH} \geq 500$, $M_{\rm disk}/M_{\rm BH} \leq 1.5 \times 10^3$)}}\\
        \tableline
        \textbf{v169} &  5.0 & 1.6 & 5.0  & 3.0\,(23\%) & 4.0 & 4.0 & 4.0 & 80 & 90 & 169 & 7.29  \\
        \textbf{v183} &  5.0 & 1.6 & 10.0 & 3.0\,(17\%) & 4.0 & 9.0 & 4.0 & 80 & 90 & 183 & 6.36  \\
        \textbf{v202} & 10.0 & 2.0 & 5.0  & 3.0\,(17\%) & 9.0 & 4.0 & 4.0 & 80 & 90 & 202 & 6.42  \\
        \textbf{v217} & 10.0 & 2.0 & 10.0 & 3.0\,(13\%) & 9.0 & 9.0 & 4.0 & 80 & 90 & 217 & 5.73  \\
        \textbf{v231} & 10.0 & 2.0 & 15.0 & 3.0\,(11\%) & 9.0 & 9.0 & 4.0 & 80 & 90 & 231 & 5.22 \\
        \tableline
        \multicolumn{12}{c}{\textbf{Massive disk models ($M_{\rm disk}/M_{\rm BH}\,=\,2\times10^3$)}}\\
        \tableline
        \textbf{v244} & 10.0 & 2.0 & 20.0 & 3.0\,(9\%) & 9.0 & 9.0 & 4.0 & 80 & 90 & 244 & 4.81 \\
        \enddata
        \tablecomments{
            \textbf{(1)} Model names indicate stellar velocity dispersion in the galactic nuclei. 
            \textbf{(2)} Initial stellar bulge mass. 
            \textbf{(3)} Initial half-mass radius of stellar bulge. 
            \textbf{(4)} Initial stellar disk mass. 
            \textbf{(5)} Initial gas disk mass and initial gas fraction defined as $M_{\rm gas}/M_{\rm baryon}$. 
            \textbf{(6)}–\textbf{(8)} the bulge star particle mass, the disk star particle mass, and the gas particle mass, respectively.
            \textbf{(9)} The gravitational softening of gas particles.
            \textbf{(10)} The accretion radius of the sink particle corresponds to three times the gravitational softening length of the sink particle.
            \textbf{(11)} Vertical velocity dispersion within $R_{\rm eff, bulge}$ at 200 Myr in an isolated galactic disk simulation, which was used as the initial condition for the merger simulations.
            \textbf{(12)} The $v_{\rm esc}^2/v_{\rm c}^2$ serves as an indicator of the tidal response \citep[e.g.,][]{springel1999,barnes2016}. We evaluate this quantity at 5 kpc, which roughly corresponds to the half-mass radius of the stellar disk.
        }
\end{deluxetable*}

\startlongtable
\begin{deluxetable*}{lccccccccc}
	\tablecaption{Properties of Identical Galaxy Merger Models\label{tab:merger}}
	\tablewidth{0pt}
	\tablehead{
		\colhead{Model} &
        \colhead{$\sigma^*_{z}$} &
		\colhead{$r_{\rm peri, init}$} &
        \colhead{$T_{\rm end}$} &
        \colhead{$\Delta M_{\rm SF}$} &
        \colhead{$\Delta M_{\rm BH,iso}$} &
        \colhead{$\Delta M_{\rm BH,col}$} &
        \colhead{SFR$_{\rm max}$} &
        \colhead{$L_{\rm AGN,max}$} &
        \colhead{$f_{\rm LAGN12}$} \\
		\colhead{} &
        \colhead{[$\rm km\,s^{-1}$]} &
		\colhead{[kpc]} &
        \colhead{[Myr]} &
        \colhead{[$10^{10}\,M_\odot$]} &
        \colhead{[$10^7\,M_\odot$]} &
        \colhead{[$10^7\,M_\odot$]} &
		\colhead{[$M_\odot\,{\rm yr^{-1}}$]} &           
		\colhead{[$10^{12}\ L_\odot$]} &
		\colhead{(\%)} \\
		\colhead{\textbf{(1)}} &
		\colhead{\textbf{(2)}} &
		\colhead{\textbf{(3)}} &
        \colhead{\textbf{(4)}} &
        \colhead{\textbf{(5)}} &
        \colhead{\textbf{(6)}} &
		\colhead{\textbf{(7)}} &
        \colhead{\textbf{(8)}} &
        \colhead{\textbf{(9)}} &
        \colhead{\textbf{(10)}} 
    }
    \startdata
    \multicolumn{10}{c}{\textbf{Small bulge models ($M_{\rm bulge}/M_{\rm BH}\,\leq\,200$)}}\\
    \tableline
    \ModelName{126}{50} & 126 & 50 & 926  & 3.95 & 0.72  & 1.69 & 101 & 3.5 & 1.2 \\
    \ModelName{126}{40} & 126 & 40 & 907  & 3.42 & 1.25  & 2.09 & 111 & 6.0 & 1.2 \\
    \ModelName{126}{30} & 126 & 30 & 887  & 3.57 & 0.59  & 1.65 & 109 & 1.5 & 0.8 \\
    \ModelName{126}{25} & 126 & 25 & 877  & 3.71 & 1.61  & 1.10 & 109 & 6.7 & 1.1 \\
    \ModelName{126}{15} & 126 & 15 & 861  & 3.44 & 1.05  & 1.87 & 108 & 4.5 & 1.2 \\
    \ModelName{147}{50} & 147 & 50 & 906  & 4.11 & 0.16  & 1.45 & 123 & 2.4 & 0.8 \\
    \ModelName{147}{40} & 147 & 40 & 885  & 3.78 & 0.44  & 2.08 & 123 & 4.5 & 1.2 \\
    \ModelName{147}{30} & 147 & 30 & 859  & 3.86 & 0.60  & 2.48 & 142 & 3.9 & 1.8 \\
    \ModelName{147}{25} & 147 & 25 & 850  & 3.99 & 0.49  & 1.73 &  96 & 2.9 & 0.9 \\
    \ModelName{147}{15} & 147 & 15 & 829  & 3.81 & 0.64  & 2.62 & 114 & 5.2 & 1.3 \\
    \tableline
    \multicolumn{10}{c}{\textbf{Massive bulge models ($M_{\rm bulge}/M_{\rm BH} \geq 500$, $M_{\rm disk}/M_{\rm BH} \leq 1.5 \times 10^3$)}}\\
    \tableline
    \ModelName{169}{50} & 169 & 50 & 962 & 4.14 & 0.41 & 4.22 & 118 & 15.8 & 1.6 \\
    \ModelName{169}{40} & 169 & 40 & 936 & 4.09 & 0.48 & 1.70 & 127 &  4.6 & 0.5 \\
    \ModelName{169}{30} & 169 & 30 & 918 & 4.08 & 0.68 & 1.59 & 119 &  2.9 & 0.6 \\
    \ModelName{169}{25} & 169 & 25 & 887 & 3.78 & 0.31 & 7.69 & 113 & 35.4 & 1.4 \\
    \ModelName{169}{15} & 169 & 15 & 885 & 3.85 & 0.57 & 2.54 & 108 &  3.3 & 1.4 \\
    \ModelName{183}{50} & 183 & 50 & 872 & 4.03 & 0.0 & 1.63 & 142 &  2.5 & 0.7 \\
    \ModelName{183}{40} & 183 & 40 & 852 & 4.18 & 0.0 & 3.76 & 123 &  9.9 & 1.0 \\
    \ModelName{183}{30} & 183 & 30 & 829 & 4.20 & 0.0 & 1.64 & 119 &  5.9 & 0.8 \\
    \ModelName{183}{25} & 183 & 25 & 814 & 4.22 & 0.0 & 1.69 & 145 &  6.3 & 1.0 \\
    \ModelName{183}{15} & 183 & 15 & 797 & 3.91 & 0.0 & 5.83 & 127 & 11.1 & 3.6 \\
    \ModelName{202}{50} & 202 & 50 & 899 & 4.25 & 0.22 & 2.03 & 112 & 10.9 & 0.9 \\
    \ModelName{202}{40} & 202 & 40 & 888 & 4.14 & 0.24 & 1.68 & 134 &  2.5 & 0.6 \\
    \ModelName{202}{30} & 202 & 30 & 848 & 4.10 & 0.45 & 4.85 & 104 & 23.8 & 1.2 \\
    \ModelName{202}{25} & 202 & 25 & 856 & 3.79 & 1.92 & 3.00 & 101 & 18.6 & 1.4 \\
    \ModelName{202}{15} & 202 & 15 & 828 & 3.65 & 0.05 & 5.16 &  84 &  4.5 & 2.6 \\
    \ModelName{217}{50}  & 217 & 50 & 840 & 3.82 & 0.0 & 23.9 & 114 & 137.9 & 2.2 \\
    \ModelName{217}{40}  & 217 & 40 & 816 & 3.99 & 0.0 & 12.2 & 236 &  42.0 & 3.0 \\
    \ModelName{217}{30}  & 217 & 30 & 784 & 4.10 & 0.0 & 2.77 & 163 &   5.4 & 1.4 \\
    \ModelName{217}{25}  & 217 & 25 & 760 & 4.22 & 0.0 & 2.27 & 138 &   5.6 & 1.4 \\
    \ModelName{217}{15}  & 217 & 15 & 743 & 4.36 & 0.0 & 8.20 & 198 &  53.9 & 2.1 \\
    \ModelName{231}{50} & 231 & 50 & 805 & 3.86 & 0.0 & 7.08 & 129 & 16.5 & 2.8 \\
    \ModelName{231}{40} & 231 & 40 & 785 & 4.08 & 0.0 & 2.91 & 232 & 10.9 & 1.3 \\
    \ModelName{231}{30} & 231 & 30 & 756 & 3.55 & 0.0 & 6.79 & 190 & 21.1 & 1.9 \\
    \ModelName{231}{25} & 231 & 25 & 736 & 3.55 & 0.0 & 6.03 & 181 & 21.3 & 2.9 \\
    \ModelName{231}{15} & 231 & 15 & 711 & 3.23 & 0.0 & 4.39 & 180 &  7.2 & 2.2 \\
    \tableline
    \multicolumn{10}{c}{\textbf{Massive disk models ($M_{\rm disk}/M_{\rm BH}\,=\,2\times10^3$)}}\\
    \tableline
    \ModelName{244}{50} & 244 & 50 & 786 & 3.19 & 0.07 & 1.20 & 112 &  3.2 & 0.2 \\
    \ModelName{244}{40} & 244 & 40 & 762 & 3.00 & 0.39 & 3.50 &  90 &  9.2 & 1.7 \\
    \ModelName{244}{30} & 244 & 30 & 722 & 2.97 & 0.01 & 2.73 & 100 &  6.9 & 1.4 \\
    \ModelName{244}{25} & 244 & 25 & 699 & 2.83 & 0.24 & 5.69 &  91 & 21.3 & 2.2 \\
    \ModelName{244}{15} & 244 & 15 & 674 & 2.75 & 0.21 & 2.59 & 123 &  3.7 & 1.4 \\
    \enddata
    \tablecomments{
        \textbf{(1)} Model names encode each component: v= stellar velocity dispersion of progenitor and P=initial pericentric distance. 
        \textbf{(2)} Stellar velocity dispersion in the galactic nuclei of the progenitor.
        \textbf{(3)} Initial pericentric distance. 
        \textbf{(4)} End time of simulations. We stopped the merger simulation when a sink particle binary formed. The criteria are described in Section \ref{sec:merger}.
        \textbf{(5)} Total stellar mass formed in the merger system.
        (6) Combined mass growth of the two SMBHs, $\Delta M_{\rm BH,1} + \Delta M_{\rm BH,2}$, before 300~Myr, and (7) that after 300~Myr, estimated with the CND model \citep{kawakatu2020}. 
        The first pericentric passage occurs at 320--360~Myr in all models, so column (6) covers only the period before the first passage. 
        The sum of columns (6) and (7) equals the sum of the $\Delta M_{\rm BH}$ values of the two SMBHs in Figure \ref{fig:SMBH_evolution}.
        (8) $\mathrm{SFR_{max}}$ and (9) $L_{\rm AGN,max}$ denote the peak star formation rate and the peak total AGN luminosity, $L_{\rm AGN,tot} = L_{\rm AGN,1} + L_{\rm AGN,2}$, during the galaxy merger, respectively. $L_{\rm AGN}$ is estimated using the analytical CND model (Kawakatu et al. 2020). 
        (10) Luminous AGN duty cycle, $f_{L_{\rm AGN12}}$, given by Equation~\eqref{eq:agn_stage_duty_cycle} evaluated over the entire merger simulation instead of a single merger stage, i.e., the fraction of $T_{\rm end}$ during which $L_{\rm AGN,tot} > 10^{12}\,L_\odot$. Figure~10(b) shows the same quantity for each merger stage.
    }
\end{deluxetable*}

\section{Models and Methods}
\label{sec:method}

We performed 40 merger simulations, each involving two initially identical galaxies, using the eight progenitor models listed in Tables \ref{tab:progen} and \ref{tab:merger}.
For simplicity, we focused on the case of identical galaxy mergers in order to explore general trends with a numerically simplified model. Moreover, major mergers are thought to play a crucial role in establishing coevolutionary relationships.\par

\subsection{Numerical Methods}
We used the \textit{N}-body/smoothed particle hydrodynamics (SPH) code ASURA to perform galaxy merger simulations \citep{saitoh2008, saitoh2013}.
We computed the self-gravitational interactions among the gas, stars, dark matter, and sink particles.
ASURA adopts a parallel tree method that follows the parallelization strategy of \citet{makino2004}.
To accelerate the calculation of gravitational interactions, ASURA employs Phantom-GRAPE \citep{tanikawa2013}, a software emulator of GRAPE \citep{sugimoto1990}.

The dynamics of the interstellar medium were calculated using Density-Independent SPH \citep{saitoh2013}, a method that can correctly handle contact discontinuities.
Hydrodynamics and radiative cooling were treated with operator splitting: the hydrodynamic variables were advanced explicitly, and radiative cooling was then integrated with the exact solver of \cite{zhu2017}.
The cooling function was calculated using \textsc{Cloudy} version 13.05 \citep{ferland2013} under the optically thin assumption based on gas metallicity.
Chemical evolution was included using CELib \citep{saitoh2017}.
We adopted solar metallicity as the initial gas metallicity, broadly consistent with the observed mass–metallicity relation at cosmic noon for galaxies with stellar masses comparable to those in our models \citep{sanders2021}.\par

\subsection{Star Formation and Stellar Feedback}
We modeled star formation by stochastically converting cold and dense ($T\,\leq\,100$ ${\rm K}$, $n_{\rm H}\,\geq\,100$ ${\rm cm^{-3}}$) gas particles into star particles following \cite{saitoh2008,saitoh2009}.
We adopted a dimensionless star formation efficiency of $C_{*}$ = 0.033 in the simulation. This parameter is distinct from $C_{\rm sf}$ in the CND model described in Section \ref{sec:kawakatu-model}.
Each star particle represented a simple stellar population (SSP).
We adopted the initial mass function of \cite{salpeter1955}.\par

We included momentum feedback from Type II supernovae following the FIRE-2 model \citep{hopkins2018}.
We also included metal enrichment of the surrounding gas by SN explosions, using the yields of \cite{nomoto2013}.
For further details, refer to Section 2 of \cite{yutani2025}.\par

We also included heating in H II regions by raising the temperature of gas particles around young stars to $10^4$ K.
The heating region was determined by a Str$\rm \ddot{o}$mgren volume approach \citep{hopkins2012,baba2015}.\par

\subsection{Gas Accretion and AGN Feedback}
\label{sec:method-accretion}

We evaluated the accretion rate onto the sink particle based on the angular momentum and kinetic energy of the gas in its vicinity.
A gas particle was accreted onto a sink particle when it entered the accretion radius $r_{\rm acc}$ (Section \ref{sec:merger-param}) and satisfied both of the following conditions:
\begin{enumerate}
    \item The kinetic energy of the gas particle relative to the SMBH was smaller than the magnitude of its gravitational potential energy due to the SMBH, and
    \item The angular momentum of the gas particle was smaller than
    \begin{equation}
        J_{\rm acc} = r_{\rm acc}\sqrt{\frac{G M_{\rm sink}}{\sqrt{r_{\rm acc}^{2}+\epsilon_{\rm sink}^{2}}}},
    \end{equation}
\end{enumerate}
where $\epsilon_{\rm sink}$ denotes the gravitational softening length of the sink particle and was set to one-third of $r_{\rm acc}$.\par

We also included isotropic AGN feedback by injecting thermal energy
\begin{equation}
    E_{\rm ej} = \eta_{\rm AGN}\,\Delta M_{\rm sink}\,c^{2},
    \label{eq:Eej,agn}
\end{equation}
weighted by the standard cubic spline kernel \citep{monaghan1985} to the gas particles surrounding the sink particle.
Here, $\Delta M_{\rm sink}$ is the gas mass accreted onto a sink particle during one timestep at $r_{\rm acc}$, and $\eta_{\rm AGN}$ is a free parameter representing the energy-loading efficiency.
We adopted $\eta_{\rm AGN}=0.2\%$ following previous studies \citep{kawaguchi2020, yutani2022, yutani2024}.
AGN winds can convert kinetic energy into thermal energy through shocks when they interact with the surrounding gas \citep{king2015}. 
We do not resolve the wind-launching region or the structure of these shocks. 
We therefore use a thermal feedback prescription to model energy injection into the surrounding gas.\par

\subsection{The Parameters of Merger Progenitors}
\label{sec:merger-param}

Each progenitor consisted of an NFW dark-matter (DM) halo, a classical stellar bulge (S\'ersic index = 4), an exponential stellar disk, an exponential gas disk, and a central SMBH. 
We represented dark matter and stars as collisionless N-body particles, gas as SPH particles, and the SMBH as a sink particle. We generated the initial particle positions and velocities using AGAMA \citep{vasiliev2019}.
We first evolved isolated galactic disks for 200 Myr; the resulting snapshots served as initial conditions for the merger simulations.
This procedure minimizes the impact of artificial effects associated with the initial structural formation.\par

In all isolated galactic disk simulations, all parameters were fixed except for the stellar potentials, particle masses, and gravitational softening lengths.
The particle masses and gas softening lengths are listed in Table \ref{tab:progen}.
The softening lengths for gas, star, and DM particles were set to be proportional to the square root of their particle masses.
The particle mass and gravitational softening of a DM particle were $4\times10^6\, M_\odot$ and 800 pc in all models.\par

The gravitational softening of the sink particles was fixed to one-third of the accretion radius, corresponding to 30 pc, ensuring that the Plummer-softened BH potential was well resolved on the accretion radius scale.
We chose an accretion radius larger than the gas particle softening length.
The fiducial accretion radius was 90~pc.
Our resolution test shows that the final combined mass of the two sink particles remains comparable when the spatial and mass resolutions are improved and the accretion radius is reduced to 60~pc (Appendix~\ref{sec-app:resolution}).
Inside 90 pc, SMBH growth was evaluated using an analytical model in post-processing.\par

The initial SMBH mass and DM halo mass were $10^8\,M_\odot$ and $5\times10^{12}\,M_\odot$, respectively.
The scale radius and concentration were 50 kpc and 3.46, obtained from COLOSSUS as typical values for a $5\times10^{12}\,M_\odot$ DM halo at redshift 2 \citep{diemer2018}.
Since we are interested in coevolutionary relationships, we focused on cosmic noon (Section \ref{sec:intro}).\par

We simulated various stellar potentials to study the relationship between galactic morphology and SMBH evolution in galaxy mergers.
The mass ratio of the bulge to SMBH ranged from 100 to 1000.
In addition, the stellar disk mass spanned from $5\times10^{10}\,M_\odot$ to $2\times10^{11}\,M_\odot$, corresponding to $M_{\rm disk}/M_{\rm BH} = 500$ to 2000.
Table \ref{tab:progen} summarizes bulge mass, effective radius of bulge, stellar disk mass, and gas disk mass.
The initial scale radii of the stellar and gas disks, $R_{\rm d}$, were fixed to 3~kpc in all models.
The effective radius of the classical bulge was determined by $4\times(M_{\rm bulge}/10^{12} M_\odot)^{0.3}\,{\rm kpc}$ suggested by \cite{gadotti2009}.\par

\subsection{Stellar Potentials of Merger Progenitors}
\label{sec:merger-progenitor}

We calculated the stellar velocity dispersion as shown in Table \ref{tab:progen}.
The stellar velocity dispersion was calculated from a snapshot evolved for 200 Myr in isolation using the $z$-component velocities of star particles within the half-mass radius of the galactic bulge, $R_{\rm eff, bulge}$.
We obtained $R_{\rm eff, bulge}$ from a kinematic decomposition following \cite{abadi2003}, in which stellar particles were separated into rotation-supported and non-rotating components, with the latter identified as the bulge.\par

\begin{figure}
    \centering
    \includegraphics[width=1.0\linewidth]{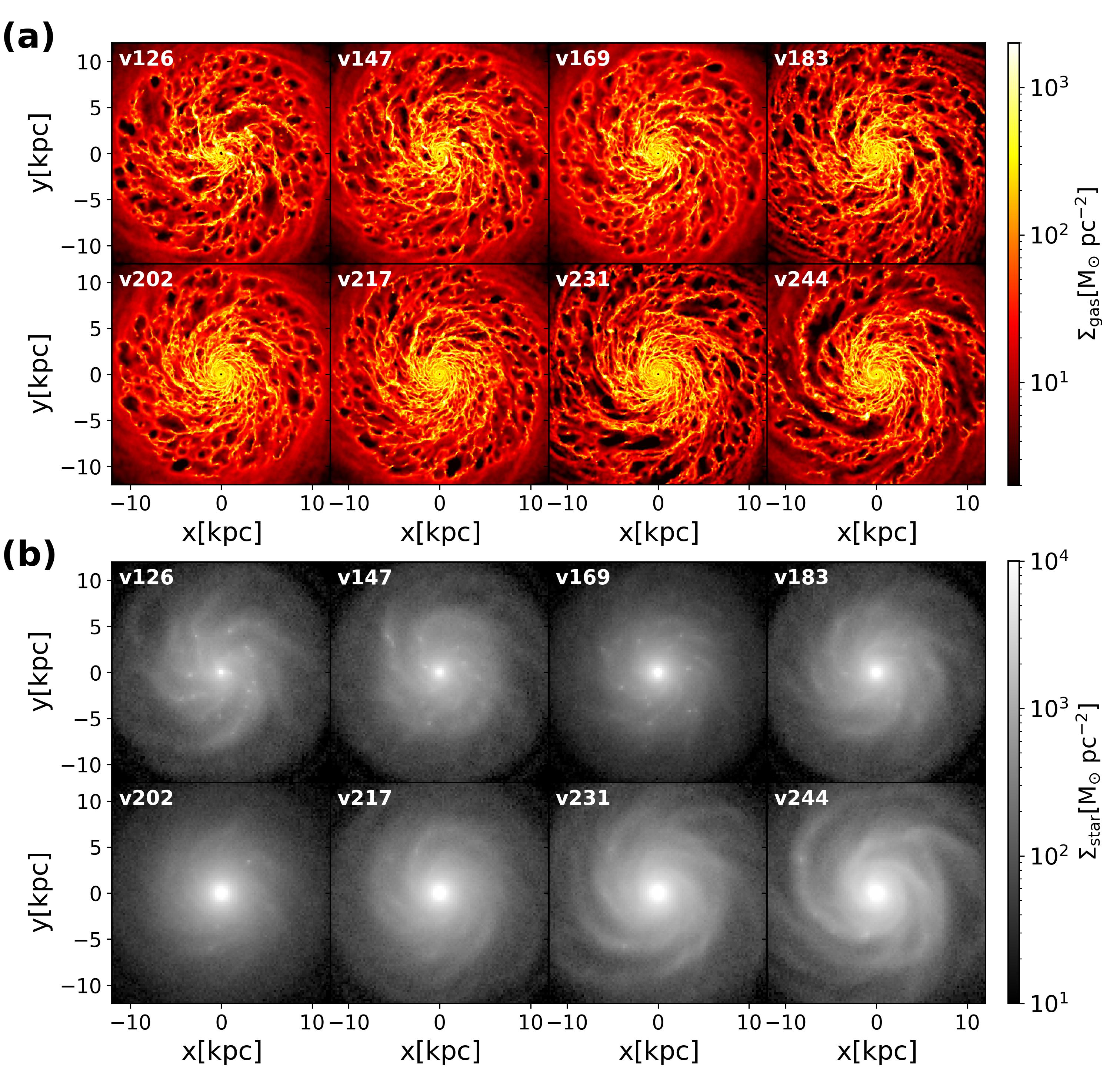}
    \caption{Gas (a) and stellar (b) surface densities of the isolated galaxy models at 200 Myr. These snapshots provide the initial conditions for the merger simulations.}
    \label{fig:disk}
\end{figure}

Figure \ref{fig:disk} shows the gas and the stellar surface density of the eight progenitors at 200 Myr.
The higher stellar velocity dispersion models have more stable (less clumpy) structures.
An exception is model v244; this model has a more massive disk compared to others (see Table 1), leading to a clumpy structure regardless of its high stellar velocity dispersion.\par

\begin{figure*}
    \centering
    {\includegraphics[width=1.0\linewidth]{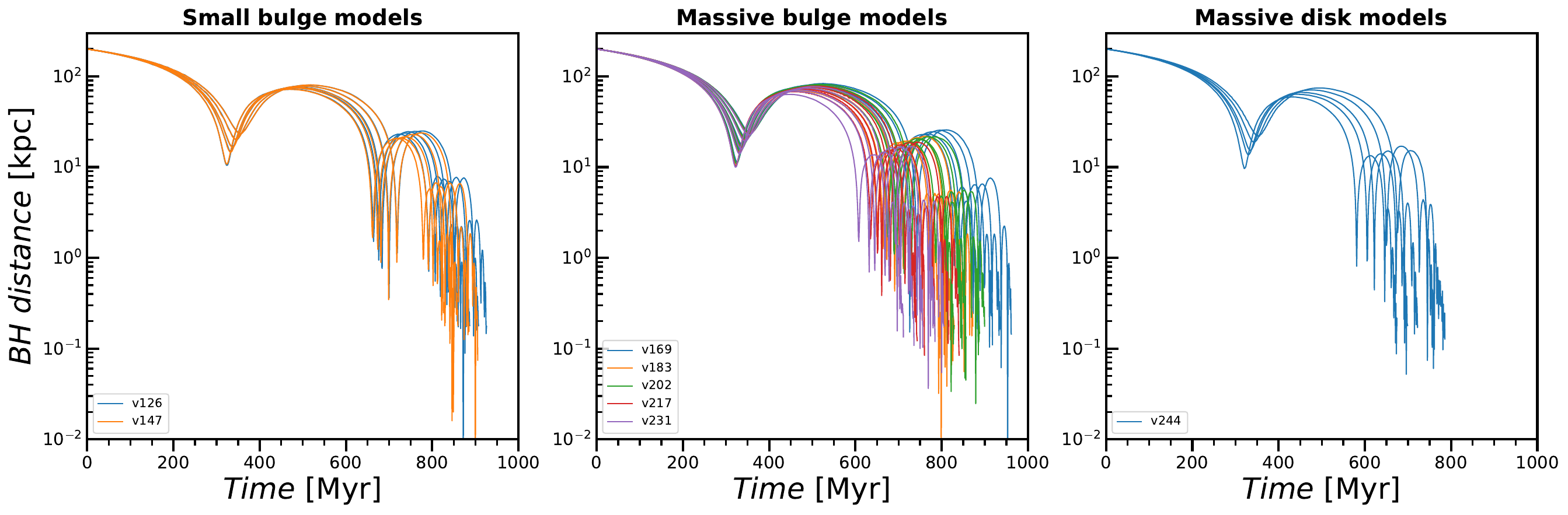}}
    \caption{The evolution of BH--BH separation in all models. From left to right, panels show the \textbf{Small bulge models} ($M_{\rm bulge}/M_{\rm BH}\leq200$), 
    the \textbf{Massive bulge models} ($M_{\rm bulge}/M_{\rm BH} \geq 500$, $M_{\rm disk}/M_{\rm BH} \leq 1.5 \times 10^3$), and the \textbf{Massive disk models} ($M_{\rm disk}/M_{\rm BH} = 2 \times 10^3$).}
    \label{fig:bhdis}
\end{figure*}

We divided the eight progenitor models into three categories as shown in Table~\ref{tab:progen}.
The first category is \textbf{Small bulge models}, which have a bulge-to-BH mass ratio of 200 or lower.
In the local universe, the bulge-to-BH mass ratio is around 200 \citep{kormendy2013}.
These models frequently show clumpy structures as shown in Figure~\ref{fig:disk}.
The second category is the \textbf{Massive bulge models}, defined as those with a bulge-to-BH mass ratio of at least 500 and a disk-to-BH mass ratio of at most $1.5 \times 10^3$. In this category, the velocity dispersion is at least 169~km~s$^{-1}$. 
The final category is the \textbf{Massive disk models}, defined as those with a disk-to-BH mass ratio of $2 \times 10^3$. The model in this category (v244) also has a massive bulge ($M_{\rm bulge}/M_{\rm BH} = 10^3$), but its disk is more massive than those of the \textbf{Massive bulge models}.\par

\subsection{Galaxy Merger Simulations}
\label{sec:merger}

We performed 40 identical galaxy merger simulations with eight progenitors as shown in Table \ref{tab:merger}. 
We adopted coplanar prograde, nearly parabolic orbits because galaxy merger orbits are typically close to parabolic \citep[e.g.,][]{khochfar2006}.

The initial relative velocity was calculated as $v_{\rm sys} = \sqrt{(4GM_{\rm core})/R_{\rm init}}$, where $R_{\rm init}$ is the initial systemic separation and $M_{\rm core}$ is the mass of an NFW DM halo within the scale radius.
Because $M_{\rm core}$ is smaller than the total mass of each progenitor, the orbits are in fact bound, with eccentricities slightly below unity.
In this study, we fixed $R_{\rm init}$ to 200 kpc and changed the pericentric distance from 15 to 50 kpc, as shown in Table~\ref{tab:merger}.
We used coplanar merger orbits as a simple basis for comparison.\par

We terminated the simulations when a sink–sink binary formed.
Specifically, the simulations were stopped only when both of the following conditions were satisfied: (1) the separation between the two sink particles became smaller than 180 pc, six times the gravitational softening length of the sink particles, and (2) their total energy was negative.\par

We did not apply any artificial repositioning or centering to the sink particles.
Apart from accretion, they were evolved in the same way as the other collisionless particles.
Their orbital decay therefore resulted from resolved gravitational interactions with the surrounding matter.
The sink particle mass is more than 1000 times the mass of an individual star particle.
Under energy equipartition, the sink velocity dispersion is smaller than the stellar velocity dispersion by a factor of $(m_\star/M_{\rm sink})^{1/2}<0.032$.
DM particles are more massive, with $(m_{\rm DM}/M_{\rm sink})^{1/2} = 0.2$, but their large softening length (800 pc) suppresses close encounters with the sink particles.
Brownian motion is therefore not expected to displace the sink particles significantly from the local potential minima.\par

\subsection{Estimating SMBH Growth}
\label{sec:kawakatu-model}

In this study, the accretion radius of the sink particle is 90 pc as shown in Table~\ref{tab:progen}.
Since this scale is much larger than the inner radius of the circumnuclear disk associated with the SMBH, we used an analytical SN-driven turbulent disk model in post-processing to bridge the gap between the simulation resolution and the unresolved inner accretion flow \citep{kawakatu2008, kawakatu2020}.
The model describes a circumnuclear disk in which turbulence maintained by supernova explosions regulates black hole growth.\par

In the CND model, the SMBH accretion rate is related to the SFR.
From \cite{kawakatu2020}, the SMBH accretion rate is given by

\begin{equation}
    \begin{aligned}
    \dot{M}_{\rm BH}={}& 0.005\,M_\odot\,{\rm yr}^{-1}
    \left(\frac{r_{\rm in}}{1\,{\rm pc}}\right)
    \left(\frac{C_{\rm sf}}{10^{-7}\,{\rm yr}^{-1}}\right) \\
    &\times
    \left(\frac{\Sigma_{r_{\rm in}}}{1\,{\rm g\,cm}^{-2}}\right)
    \left(\frac{M_{\rm BH}}{10^{7}\,M_\odot}\right)^{-1},
    \end{aligned}
    \label{eq:mdot}
\end{equation}

where $r_{\rm in}$ is the inner radius of the disk, $C_{\rm sf}$ is the star formation coefficient, and $\Sigma_{r_{\rm in}}$ is the gas surface density at $r_{\rm in}$.
We fixed the inner radius $r_{\rm in}$ at 1 pc following \cite{kawakatu2020}.
We obtained the amount of gas in the disk, $M_{\rm gas} (<r_{\rm acc})$, from the gas accretion rate at 90 pc in our simulation.
The SFR in the disk can be estimated as $C_{\rm sf} M_{\rm gas} (<r_{\rm acc})$, and the evolution of the gas mass in the disk can be estimated similarly.
\citet{kawaguchi2020} suggested that a high star formation coefficient, $C_{\rm sf}=10^{-6}\,{\rm yr}^{-1}$, is consistent with observational results for high-redshift luminous QSOs.
Since gas-rich mergers frequently reach super-Eddington accretion, we adopt $C_{\rm sf} = 10^{-6}\,{\rm yr}^{-1}$ in this study.
We examined the dependence of our results on $C_{\rm sf}$ in Appendix~\ref{sec-app:Csf_dependence}.
Although the amount of SMBH mass growth depends on $C_{\rm sf}$, its qualitative dependence on $M_{\rm bulge}/M_{\rm disk}$ remains unchanged for the tested values of $C_{\rm sf}$ between $10^{-7}$ and $10^{-6}\,{\rm yr}^{-1}$.\par

Following Kawakatu et al. (2020), we adopted a gas surface density profile of $\Sigma_{\rm gas} = \Sigma_{\rm r_{\rm in}} (r/r_{\rm in})^{-1.5}$ as a prescribed profile in the unresolved CND model.
We then obtained the gas surface density at the inner radius as

\begin{equation}
    \Sigma_{\rm r_{\rm in}} = \frac{M_{\rm gas}(<r_{\rm out})}{4\pi r_{\rm in}(\sqrt{r_{\rm out}r_{\rm in}} - r_{\rm in})},
    \label{eq:sigma_cnd}
\end{equation}

where $r_{\rm out}$ is the radius of the outer edge of the CND.
We calculated $r_{\rm out}$ as $(M_{\rm BH}/\pi\Sigma_{\rm gas})^{0.5}$ following \cite{kawakatu2020}.
From Equations~\eqref{eq:mdot} and \eqref{eq:sigma_cnd}, we can estimate the gas accretion rate at the inner radius of the disk in post-processing.\par

We updated the SMBH mass as it grew in the CND calculation and used this updated mass in Equation~\eqref{eq:mdot} and in the calculation of $r_{\rm out}$.
This SMBH mass is distinct from the sink particle mass in the merger simulation.
Changes in SMBH growth and the associated feedback could also affect this gas supply, but this coupling is not treated self-consistently in our post-processing approach.\par

\begin{figure*}
    \centering
    \centering
    {\includegraphics[width=1.0\linewidth]{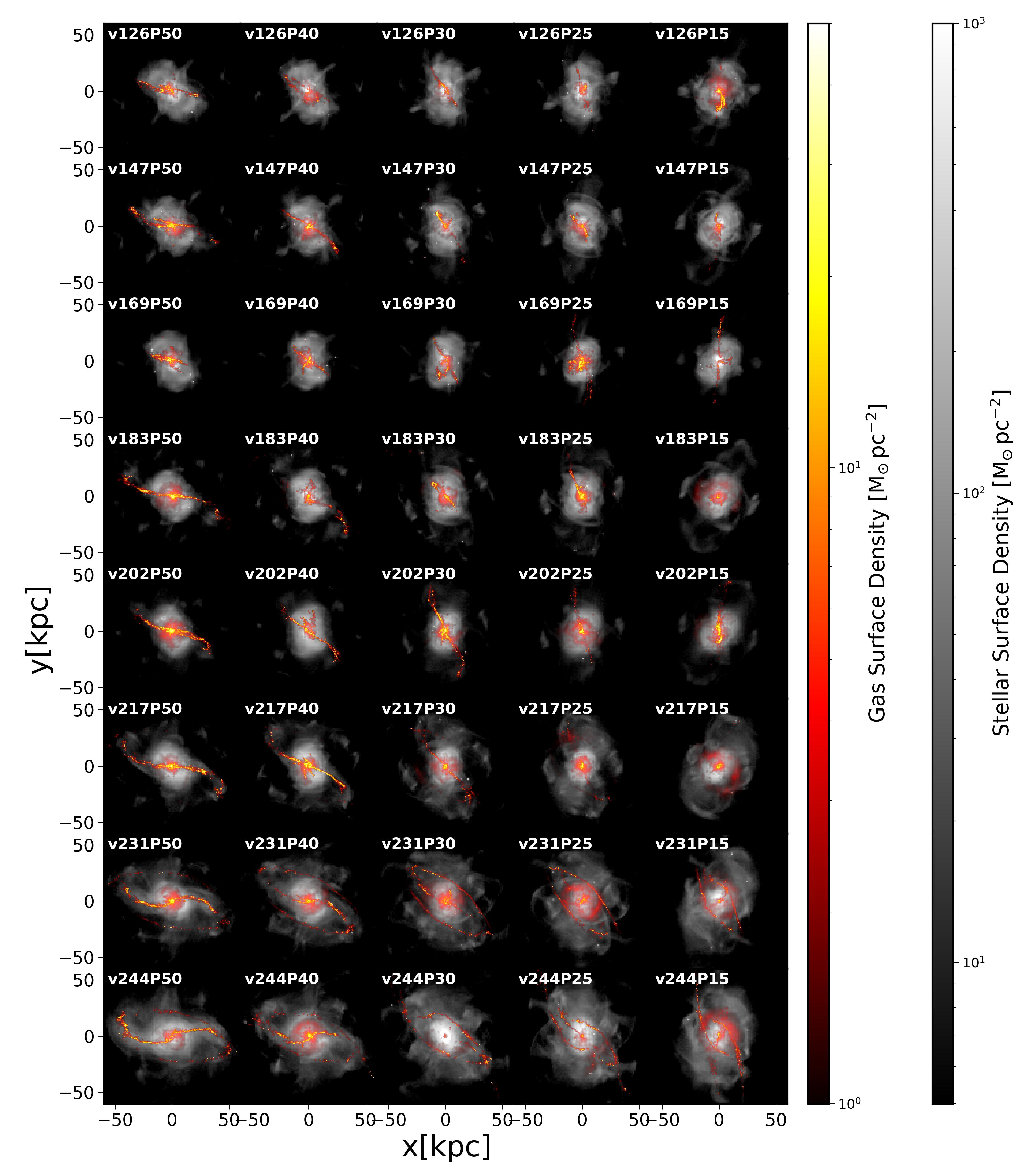}}
    \caption{Gas and stellar surface densities in the final snapshot, when the sink particle binary forms. The stellar surface density is shown in grayscale.}
    \label{fig:gasfinal}
\end{figure*}

%
%

\section{results}
\label{sec:results}

\subsection{Merger Timescales}
\label{sec:bhdis}

Figure \ref{fig:bhdis} shows the evolution of the separation between the two sink particles.
The first pericentric passage occurs at 320--360~Myr in all models.
The pericentric distance of the first pericentric passage is about 10--25 kpc.
During the first pericentric passage, the outer part of the galactic disk (beyond $\simeq 5$~kpc, roughly the half-mass radius of the stellar disk) was strongly perturbed by the companion galaxy, and tidal spiral arms developed toward its nucleus \citep{toomre1972}.
In most models, the second pericentric passage occurs after 600 Myr. 
In this study, we define the early merger stage as the period between the first and second pericentric passages, and the late merger stage as the period from the second pericentric passage to the end of each simulation.\par

The merger timescale depends mainly on the dynamical friction timescale and the initial orbital angular momentum.
Indeed, \modelname{244}{15}, which has the largest system mass and the lowest initial orbital angular momentum, formed a binary SMBH on the shortest timescale of 674 Myr, as shown in Table \ref{tab:merger}.
In contrast, \modelname{169}{50} has the smallest system mass and one of the widest initial pericentric distances and takes 962 Myr to form a binary.\par

\subsection{Stellar and Gaseous Tidal Structures}
\label{sec:tidal}

Disk–disk mergers produce tidal tails, whose morphology and strength depend on the gravitational potential of the host galaxy \citep{dubinski1996}.
The fraction of disk stars that are stripped out of the galaxy by tidal forces is primarily controlled by $\mathcal{E} = v_{\rm esc}^2/v_{\rm c}^2$, which is the ratio of the squared escape and circular velocities within the galactic disk \citep[e.g.,][]{springel1999,barnes2016}.
The ratio is evaluated at the half-mass radius of the galactic disk.
As this value decreases, the weaker binding relative to rotation makes tidal tails more likely to develop.
Therefore, larger and more massive disks are expected to produce longer and more prominent tidal tails \citep{mo1998}.
Our models span $\mathcal{E}$ values from 4.81 to 7.29, and the \textbf{Massive disk model} has the smallest $\mathcal{E}$ as shown in Table \ref{tab:progen}.
These values are consistent with those found in previous studies \citep{mo1998,springel1999,barnes2016}.
In addition, the lifetime of tidal features is also determined by $\mathcal{E}$ \citep{barnes2016}.
This is because, as the binding energy increases, the timescale for fallback accretion becomes shorter.\par

Figure~\ref{fig:gasfinal} shows the gas and stellar surface density within a $120~{\rm kpc}\times120~{\rm kpc}$ region in the final snapshot of each simulation, when the two sink particles satisfy the binary formation criteria defined in Section~\ref{sec:merger}.
Merger models with massive stellar disks (v231 and v244; $M_{\rm disk}\geq1.5\times10^{11}M_\odot$) show two prominent outer stellar arms. These arms consist of stars removed from the disk during the first pericentric passage.
This structure becomes less pronounced as $\mathcal{E}$ becomes larger, consistent with \cite{barnes2016}.\par

In addition, some models show that tidal gas spirals connect to the galactic center and are formed during the second pericentric passage.
During this passage, the nuclear disks ($\lesssim$ several kpc) are destroyed, and the tidal spirals extract angular momentum from the galactic nuclei.
In the \textbf{Massive bulge models}, tidal gas spirals are frequently observed because a large amount of gas remains in the galactic nuclei until the second pericentric passage, as shown in Section \ref{sec:gas-surface-density}.
This structure becomes more pronounced at larger pericentric distances and lower values of $\mathcal{E}$.
For small pericentric distances, a substantial amount of gas is swept out from the galactic center during the first pericentric passage, resulting in less prominent tidal tails during the second passage.\par

In addition, the sizes of the remnants may be affected by their galactic potential. 
In the surface density maps (Figure~\ref{fig:gasfinal}), for the same initial merger orbit, the remnants of the \textbf{Small bulge models} appear more compact than those of models with more massive bulges ($M_{\rm bulge} \geq 5 \times 10^{10}\,M_\odot$).
As the ratio of dissipated energy to the total energy of the galactic progenitor increases, the remnant size decreases \citep{hopkins2008a}.
Therefore, a shallower gravitational potential relatively enhances the effects of gas dissipation, leading to a higher degree of central mass concentration.\par

\begin{figure}
    \centering
    {\includegraphics[width=1.0\linewidth]{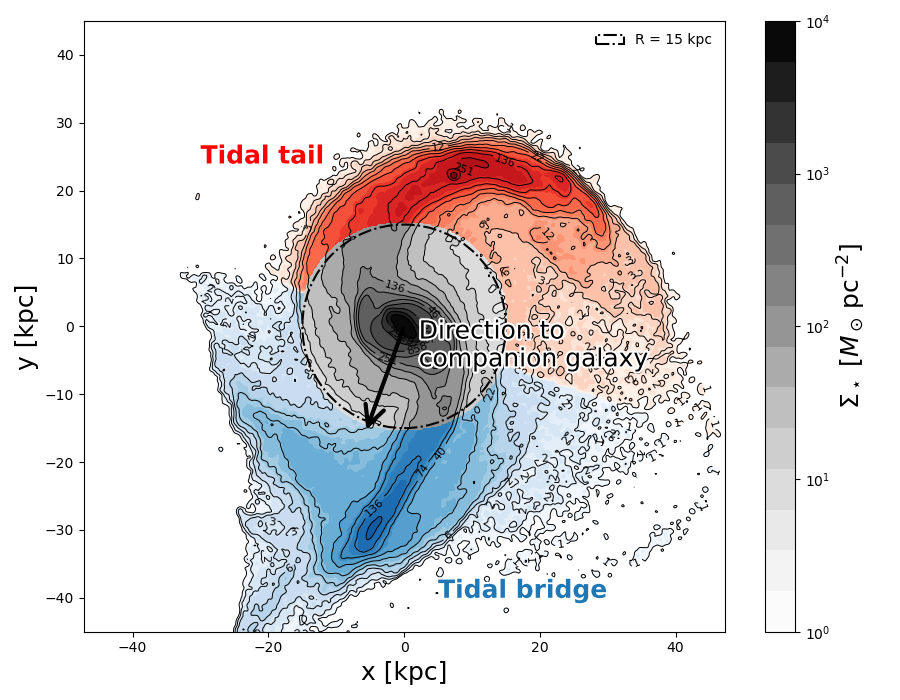}}
    \caption{Stellar surface density of \ModelName{244}{15} at $T_{\rm tid,1st}(2R_{\rm d})=T_{\rm 1st}+T_{\rm rot,2Rd}$, where $T_{\rm 1st}$ is the time of the first pericentric passage and $T_{\rm rot, 2Rd}$ is the rotation period at twice the disk scale radius. The arrow points from the parent SMBH toward the companion SMBH.}
    \label{fig:tidal}
\end{figure}

\subsection{Tidal Response}
\label{sec:tidal-response}

We examined the tidal structures formed after the first pericentric passage to investigate their dependence on $\mathcal{E}$.
Following \citet{barnes2016}, we used the snapshot at $T_{\rm tid,1st}(2R_{\rm d})=T_{\rm 1st}+T_{\rm rot,2R_d}$, where $T_{\rm 1st}$ is the time of the first pericentric passage and $T_{\rm rot,2R_d}$ is the rotation period at twice the disk scale radius.
This allows time for the perturbations produced during the passage to develop into visible tidal structures.

Figure~\ref{fig:tidal} shows the stellar surface density of \ModelName{244}{15} at $T_{\rm tid,1st}(2R_{\rm d})$, centered on one of the SMBHs.
Following \citet{barnes2016}, we identified stellar particles at $R>5R_d$ as tidal material.
We classified the tidal material as bridges when $\boldsymbol{n}\cdot\boldsymbol{q}_i > 0$ and as tails when $\boldsymbol{n}\cdot\boldsymbol{q}_i < 0$.
Here, $\boldsymbol{n}$ is the unit vector from the parent SMBH to the companion SMBH, and $\boldsymbol{q}_i$ is the unit vector from the parent SMBH to each stellar particle.

\citet{barnes2016} tracked stellar particles from the first pericentric passage to $T_{\rm tid,1st}(2R_{\rm d})$ and classified them using their positions at the maximum distance from the parent galaxy.
Most tidally stripped particles reach this distance at approximately $T_{\rm tid,1st}(2R_{\rm d})$.
We therefore used their positions at $T_{\rm tid,1st}(2R_{\rm d})$ without tracking individual trajectories.
Figure~\ref{fig:tidal} shows that this procedure clearly separates tidal tails and bridges.

\begin{figure}
    \centering
    {\includegraphics[width=1.0\linewidth]{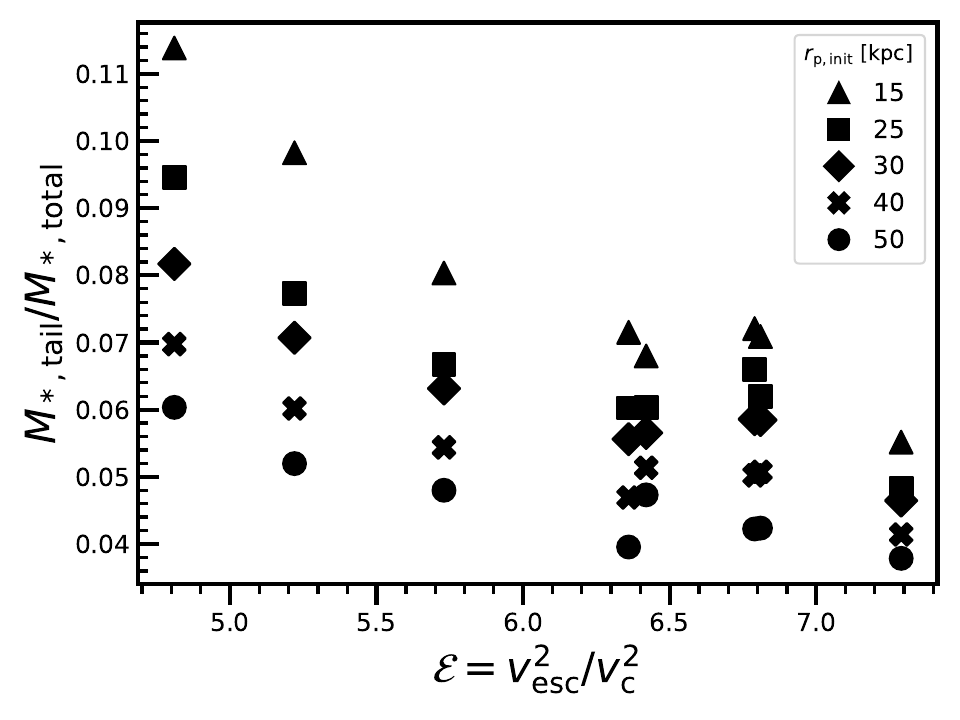}}
    \caption{Tail mass fraction after the first pericentric passage as a function of $v^2_{\rm esc}/v^2_{\rm c}$, an indicator of the tidal response \citep{springel1999,barnes2016}. Markers indicate the initial pericentric distance, $r_{\rm peri,init}$.}
    \label{fig:ftail}
\end{figure}

Figure~\ref{fig:ftail} shows that the tail mass fraction generally decreases as $\mathcal{E}$ increases.
We defined this fraction as $M_{*,\rm tail}/M_{*,\rm total}$.
Differences in the initial pericentric distance produce some scatter, but the overall trend is consistent with \citet{barnes2016}.

The tail mass fraction also increases as the initial pericentric distance decreases.
When the companion passes closer to the disk, its orbital motion is more closely resonant with the rotation of the disk stars, producing a stronger tidal response.
Reducing the initial pericentric distance from 50 to 15 kpc ($5R_d$) therefore produces more prominent tidal structures \citep[e.g.,][]{toomre1972}.

\begin{figure*}
    \centering
    {\includegraphics[width=1.0\linewidth]{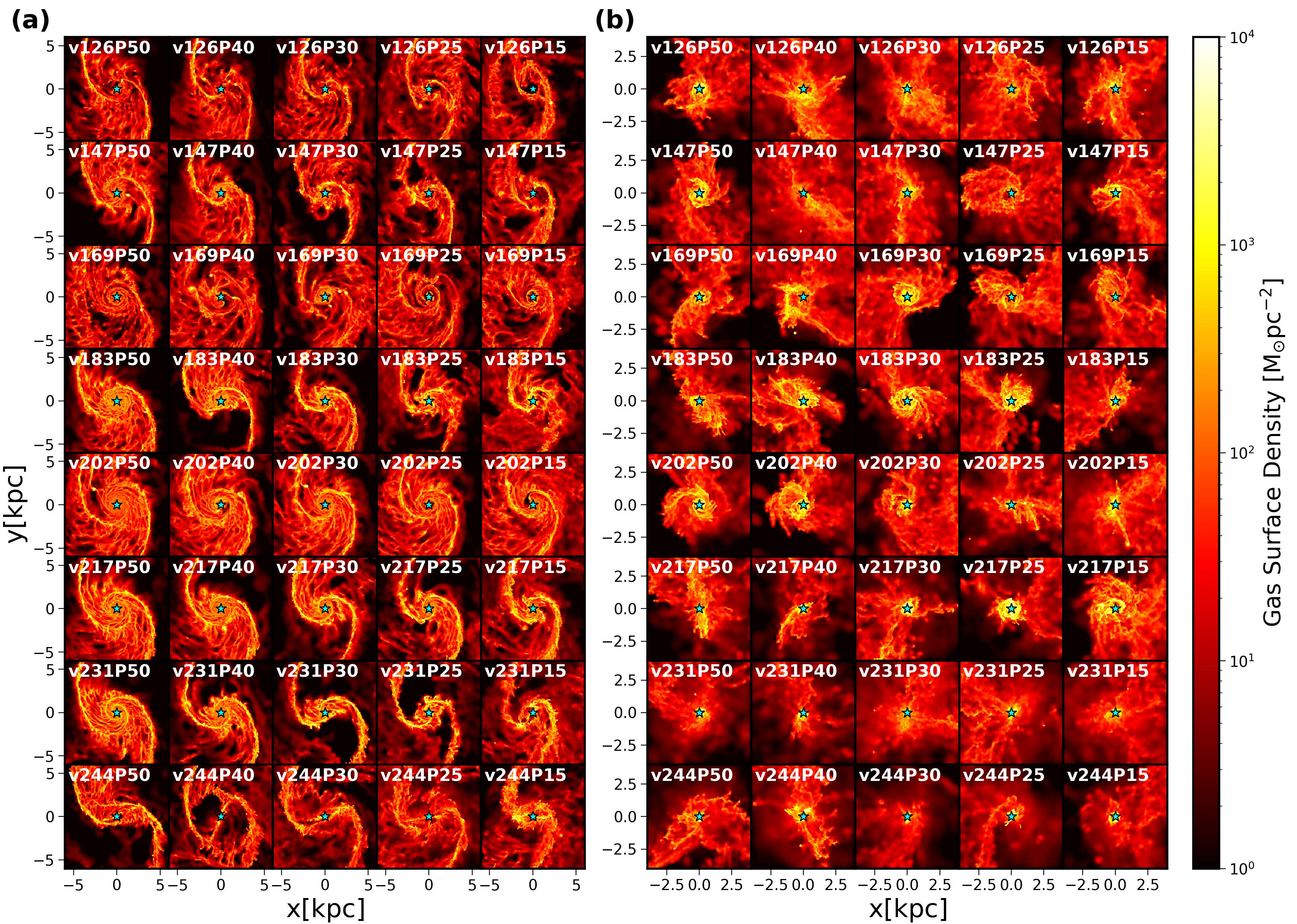}}
    \caption{Gas surface density maps at $T_{\rm tid,1st}$ (a) and $T_{\rm tid,2nd}$ (b). Here, $T_{\rm tid,1st(2nd)}=T_{\rm 1st(2nd)}+T_{\rm rot,R_d}$, where $T_{\rm 1st(2nd)}$ is the time of the first or second pericentric passage and $T_{\rm rot,R_d}$ is the initial rotation period at the disk scale radius, $R_d$. We use this interval to examine the delayed tidal response of the nuclear gas within $R_d$. The light blue star marks the SMBH at the origin. For each merger simulation, we show the nuclear region around the SMBH with the higher peak AGN luminosity over the entire simulation.}
    \label{fig:gas1st2nd}
\end{figure*}

\begin{figure*}[htbp]
    \centering
    {\includegraphics[width=\linewidth]{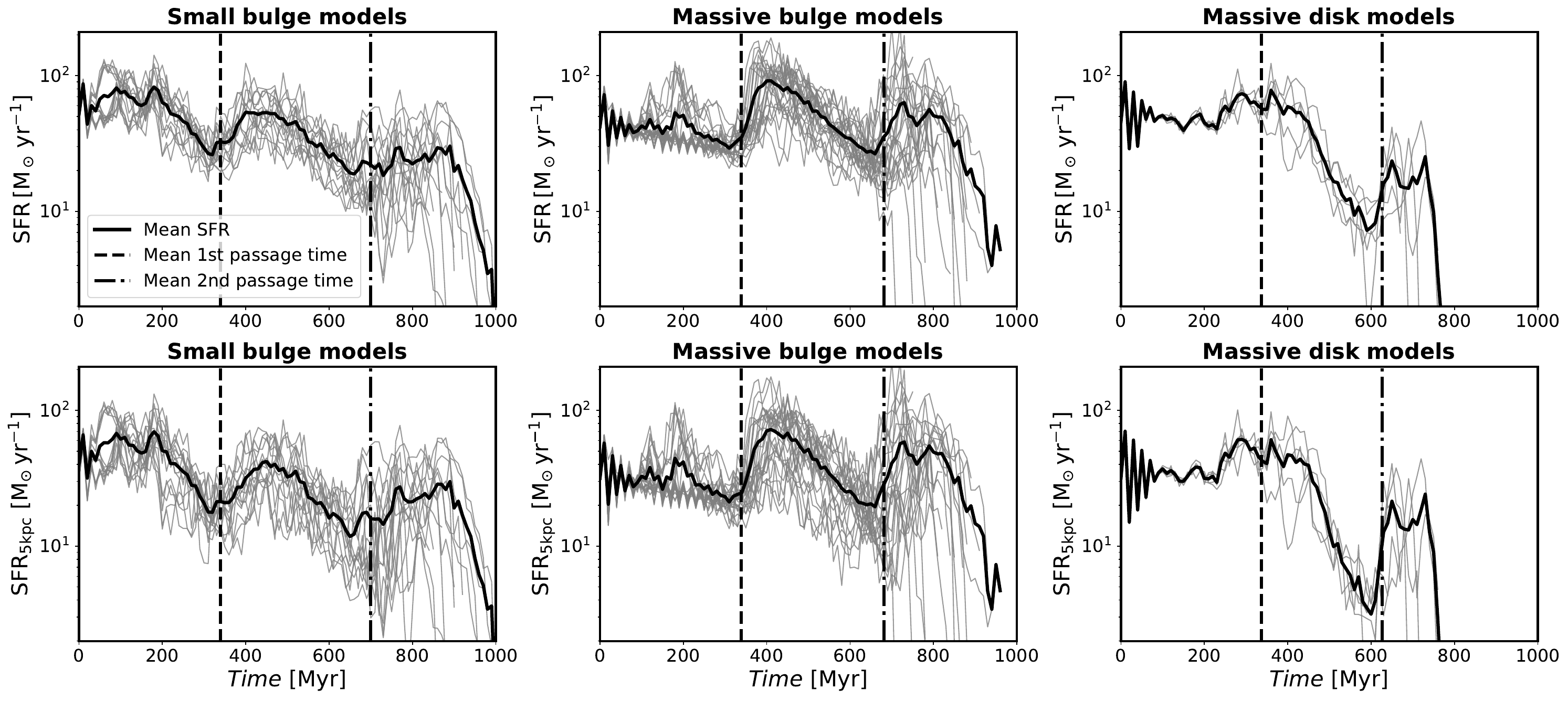}}
    \caption{Evolution of the SFR over the entire computational domain (top row) and within 5 kpc of the galactic centers (bottom row).
    The thick black line shows the arithmetic mean over all models in each category at each time.
    The vertical dashed and dash-dotted lines mark the mean times of the first and second pericentric passages, respectively.}
    \label{fig:sfr}
\end{figure*}

\subsection{Gas Surface Density in Galactic Nuclei}
\label{sec:gas-surface-density}

During the first pericentric passage, the galactic nuclei within the bulge scale are not directly perturbed, but the tidal spiral propagates into the nuclear regions.
Differences in the galactic potential produce corresponding variations in both the strength of the tidal spiral and the nuclear response to it.\par

We examined the gas surface density at $T_{\rm tid,1st(2nd)}=T_{\rm 1st(2nd)}+T_{\rm rot,R_d}$, where $T_{\rm 1st(2nd)}$ is the time of the first or second pericentric passage and $T_{\rm rot,R_d}$ is the initial rotation period at the disk scale radius.
This allows time for tidal perturbations to reach the nuclear region and change its gas distribution.\par

Figure \ref{fig:gas1st2nd}(a) shows the nuclear gas surface density at $T_{\rm tid,1st}$.
The nuclear response differs among models after the first pericentric passage.
In the \textbf{Massive disk models} (\textbf{v244}), tidal spirals disrupt the nuclear gas disks.
Some \textbf{Small bulge models} also show disruption of the central kiloparsec-scale gas disk and the presence of non-axisymmetric structures.\par

On the other hand, in some \textbf{Massive bulge models} (e.g., \textbf{v217}), the bulge potential preserves approximately axisymmetric nuclear gas disks within a few kiloparsecs.
Thus, the stellar potential affects how the nuclear gas responds to tidal perturbations.\par

During the second pericentric passage, the pericentric distance decreases to several kpc, comparable to the bulge scale (Figure \ref{fig:bhdis}), leading to the merger of the galactic nuclei.
In this passage, the bulge experiences strong tidal perturbations from the other galactic nucleus, leading to the disruption of the central kiloparsec-scale gas disk. As a result, angular momentum transport occurs in all models within the bulge.\par

Figure \ref{fig:gas1st2nd}(b) shows the nuclear gas surface density at $T_{\rm tid,2nd}$.
We find gas-rich compact structures after the second pericentric passage.
In some models, the nuclear gas disk contracts to within 1 kpc, with a surface density above 10$^3$ \Msun pc$^{-2}$.
In the final phase, corresponding to the third or fourth pericentric passages, these compact galactic nuclei collide and merge.\par

\subsection{Star Formation Rate}
\label{sec:sfr}

Figure~\ref{fig:sfr} shows the SFR histories for the three model categories.
The SFR varies with time, with increases around the pericentric passages superimposed on a broader declining trend.
The timing and strength of these increases differ among the categories and among individual merger models.
The SFRs within 5~kpc of the galactic centers (bottom row) are similar to those over the entire computational domain (top row), indicating that most star formation occurs
in these central regions.\par

\begin{figure*}
    \centering
    {\includegraphics[width=1.0\linewidth]{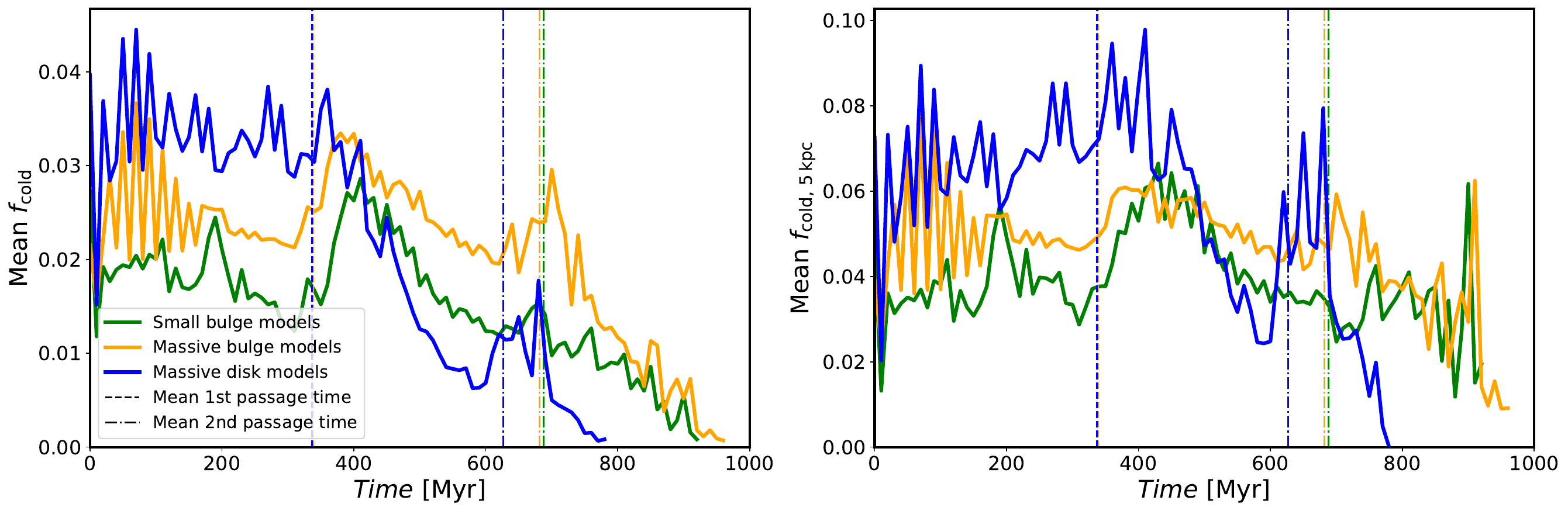}}
    \caption{
        Evolution of the cold dense gas fraction over the entire computational domain (left) and within 5~kpc of either sink particle (right).
        We select gas particles with $T \leq 100~{\rm K}$ and $n_{\rm H} \geq 100~{\rm cm^{-3}}$.
        The fraction is the mass of these particles divided by the total gas mass in the same region at each time.
        Gas particles within 5~kpc of both sink particles are counted only once.
        The green, orange, and blue curves show the arithmetic means of the individual model fractions for the \textbf{Small bulge}, \textbf{Massive bulge}, and \textbf{Massive disk models}, respectively.
        Each mean uses the models available at that time.
        The vertical dashed and dash-dotted lines mark the mean times of the first and second pericentric passages, respectively, with colors indicating the model categories.}
    \label{fig:cold_dense_gas}
\end{figure*}

Before the first pericentric passage, the mean SFR decreases in both the \textbf{Small bulge models} and the \textbf{Massive bulge models}.
Over the entire computational domain, this decline accompanies a decrease in the cold dense gas fraction, most clearly in the \textbf{Small bulge models} (Figure~\ref{fig:cold_dense_gas}; Section~\ref{sec:cold_dense_gas}). 
Within the central 5~kpc, the fraction does not decrease clearly before the first passage, so the decline there likely reflects the consumption of gas by star formation.
After the first passage, the \textbf{Massive bulge models} show a clear increase in SFR.
The \textbf{Small bulge models} also show an increase relative to their declining trend.
In the \textbf{Massive disk models}, the SFR shows a small, temporary increase around the first pericentric passage, followed by a substantial decline before the second passage.\par

After the second pericentric passage, the \textbf{Massive bulge models} show stronger star formation than the other two categories.
Their mean SFR reaches $58.5~M_\odot\,{\rm yr}^{-1}$ during this stage.
The \textbf{Small bulge models} and \textbf{Massive disk models} also show renewed star formation, but their mean SFRs remain lower.
These results show that the stellar structure of the progenitors affects the star formation history even when the initial gas mass is fixed.
The enhanced late-stage star formation in the \textbf{Massive bulge models} is consistent with \citet{mihos1996}, although these models also show increased star formation after the first passage.\par

The differences in SFR are associated with the evolution of the nuclear gas structures discussed in Section~\ref{sec:gas-surface-density}.
Some \textbf{Massive bulge models} retain nuclear gas disks after the first passage, which can provide gas for star formation during later passages.
In the \textbf{Massive disk models}, the decline in SFR after the first passage is associated with the disruption of the nuclear gas disk shown in Figure~\ref{fig:gas1st2nd}(a).
Gas consumption and stellar feedback may also contribute to the decline.
All of our simulations use coplanar prograde orbits.
The nuclear response and star formation history may differ for inclined or retrograde encounters.

\begin{figure*}
    \centering
    {\includegraphics[width=1.0\linewidth]{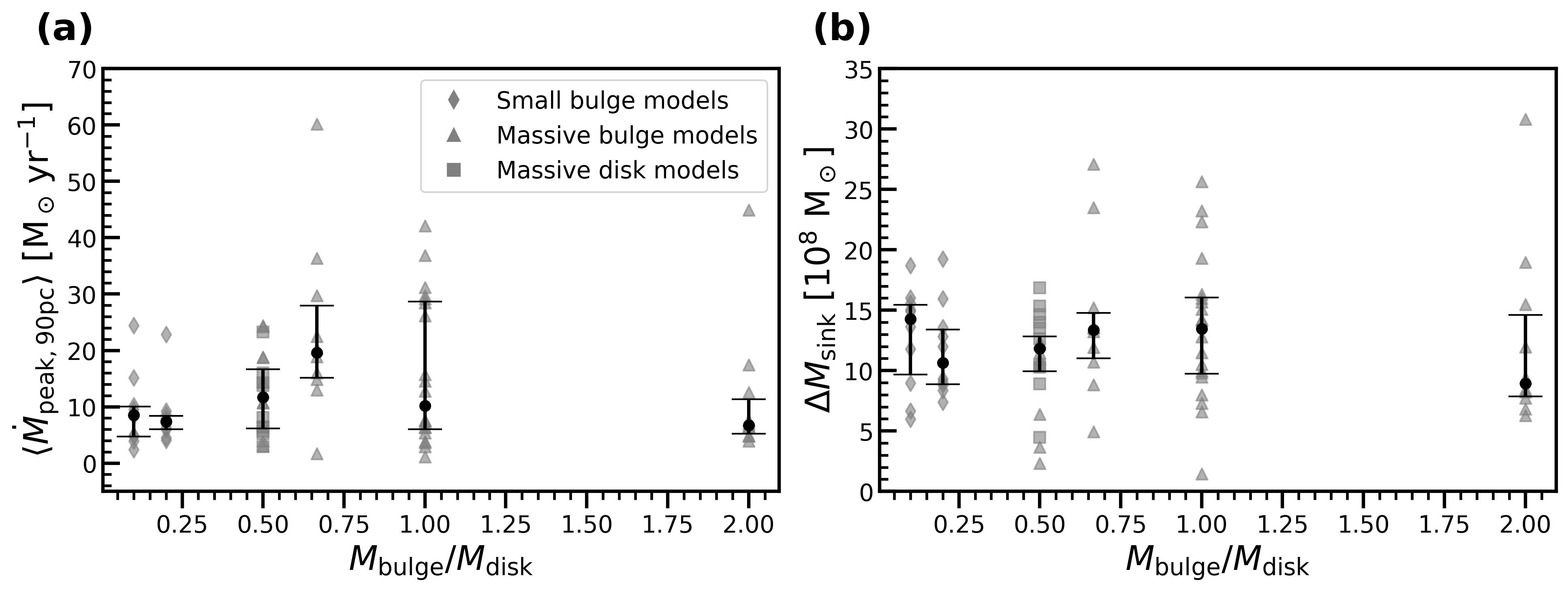}}
    \caption{
        (a) Accretion rate averaged around the peak at the 90 pc sink accretion radius, $\langle\dot{M}_{\rm peak,90\,pc}\rangle$, and (b) total gas mass accreted onto each sink particle over the entire merger simulation, $\Delta M_{\rm sink,tot}$, as functions of the progenitor bulge-to-disk mass ratio, $M_{\rm bulge}/M_{\rm disk}$.
        We identify the maximum in the original accretion history over the entire simulation, including the period before the first pericentric passage.
        We then average the accretion rate over an interval centered on this maximum, with a duration of $\Delta t_{90}=5\times2\pi\sqrt{r_{\rm acc}^3/(GM_{\rm sink})}$, where $r_{\rm acc}=90$ pc and $M_{\rm sink}$ is the sink particle mass.
        Each gray symbol represents one sink particle.
        The marker shapes distinguish the \textbf{Small bulge}, \textbf{Massive bulge}, and \textbf{Massive disk models}.
        Black circles show the medians, and the error bars span the 25th to 75th percentiles at each mass ratio.}
    \label{fig:sink_accretion}
\end{figure*}

\subsection{Evolution of the Cold Dense Gas Fraction}
\label{sec:cold_dense_gas}

We examine the cold dense gas fraction to connect the gas structures described in Section~\ref{sec:gas-surface-density} with the star formation histories in Section~\ref{sec:sfr}.
We select gas particles with $T \leq 100~{\rm K}$ and $n_{\rm H} \geq 100~{\rm cm^{-3}}$, which satisfy the temperature and density criteria of our star formation model.
We define the cold dense gas fraction as the mass of these particles divided by the total gas mass in the same region at each time.
Figure~\ref{fig:cold_dense_gas} shows this fraction over the entire computational domain (left) and within 5~kpc of either sink particle (right).
We count gas particles in the overlap of the two central regions only once.
Each curve shows the arithmetic mean of the individual model fractions in one category, using the models available at each time.\par

Before the first pericentric passage, the \textbf{Massive disk models} generally show the highest cold dense gas fraction in both regions.
This may reflect the formation of dense gas in bars and spiral arms in their massive disks.
After the first passage, the fraction temporarily increases within the central 5~kpc.
This increase is more prominent than that over the entire computational domain, suggesting that gas inflow into the central region contributes to the increase.
The fraction then decreases substantially in both regions.\par

Before the first pericentric passage, the fraction over the entire computational domain decreases in the \textbf{Small bulge models} and, more weakly, in the \textbf{Massive bulge models}, consistent with their declining SFR (Section~\ref{sec:sfr}).
After the first passage, the \textbf{Small bulge models} and the \textbf{Massive bulge models} show clear increases in the cold dense gas fraction, both over the entire computational domain and within the central 5~kpc.
These increases accompany the enhanced star formation discussed in Section~\ref{sec:sfr}.
After this increase, the \textbf{Massive bulge models} generally maintain a higher cold dense gas fraction over the entire computational domain than the other two categories until around the second passage.\par

The evolution of the cold dense gas fraction therefore provides additional context for the different star formation histories.
In particular, the temporary increase and subsequent decline in the \textbf{Massive disk models} are consistent with their SFR evolution around and after the first passage.
These fractions describe the proportion of gas that satisfies the temperature and density criteria, rather than the absolute mass of cold dense gas.\par

\subsection{Gas Accretion onto Sink Particles}
\label{sec:sink_accretion}

We first examine gas accretion onto the sink particles at 90 pc.
A gas particle is accreted only when it enters the accretion radius and satisfies the energy and angular momentum criteria in Section~\ref{sec:method-accretion}.
The increase in sink mass therefore measures the gas supply at this scale.
SMBH accretion at 1 pc is estimated separately using the CND model.

Figure~\ref{fig:sink_accretion} shows the accretion rate onto each sink particle averaged around its peak (panel (a)) and the total gas mass accreted onto each sink particle over the entire merger simulation, $\Delta M_{\rm sink,tot}$ (panel (b)), as functions of the progenitor bulge-to-disk mass ratio, $M_{\rm bulge}/M_{\rm disk}$.
Black circles show the medians, and the error bars span the 25th to 75th percentiles at each mass ratio.

To measure the strength of an accretion episode, we identified the time, $t_{\rm peak}$, of the maximum accretion rate in the original accretion history.
We searched the entire simulation, including the period before the first pericentric passage.
We then averaged the accretion rate over an interval centered on $t_{\rm peak}$, with a duration of

\begin{equation}
    \Delta t_{90}= 5\times 2\pi\sqrt{\frac{r_{acc}^{3}}{G M_{\rm sink}}},
    \label{eq:sink_averaging_interval}
\end{equation}

where $r_{\rm acc}$ is 90~${\rm pc}$ and $M_{\rm sink}$ is the sink particle mass.
This interval corresponds to five orbital periods at 90~pc estimated
from the sink mass. The averaged accretion rate is

\begin{equation}
    \left\langle\dot M_{{\rm peak},90\,\mathrm{pc}}\right\rangle=\frac{1}{\Delta t_{90}}
    \int_{t_{\rm peak}-\Delta t_{90}/2}^{t_{\rm peak}+\Delta t_{90}/2}
    \dot M_{90\,\mathrm{pc}}(t)\,dt.
    \label{eq:sink_peak_average}
\end{equation}

The median total gas mass accreted onto the sink particles shows no clear dependence on $M_{\rm bulge}/M_{\rm disk}$.
Some of the \textbf{Massive bulge models} have much higher averaged accretion rates than the \textbf{Small bulge models}.
However, the averaged accretion rates vary widely even among models with the same bulge-to-disk mass ratio.
A high bulge-to-disk mass ratio can therefore allow rapid nuclear gas accretion, although this does not occur in every merger.

Stochastic star formation and feedback may contribute to the scatter in sink mass growth.
Even when the two progenitors are initially identical, differences in their star formation and feedback histories can change their nuclear mass distributions and gravitational potentials.
Changes in the gravitational forces can also affect the sink trajectories.
These processes may produce different accretion histories for the two sinks in the same merger.

In the resolution test for \ModelName{217}{25}, the final combined sink mass is similar in the fiducial, small-softening, and high-resolution simulations, although the timing and strength of individual accretion episodes differ (Appendix~\ref{sec-app:resolution}).
We next use these gas supply histories to estimate SMBH accretion and AGN activity with the CND model.

\subsection{AGN Luminosity}
\label{sec:lagn}

We used the gas accretion histories at 90 pc as input to the CND model described in Section~\ref{sec:kawakatu-model} and estimated the SMBH accretion rates at 1 pc in post-processing.
We calculated the luminosity of each AGN as $L_{\rm AGN}=0.1\dot{M}_{\rm BH}c^2$ and summed the two contributions to obtain $L_{\rm AGN,tot}$.
The SMBH accretion rates and AGN luminosities in this section are therefore CND model estimates, whereas the sink accretion rates in Section~\ref{sec:sink_accretion} are measured directly from the merger simulations.\par

\begin{figure*}
    \centering
    {\includegraphics[width=1.0\linewidth]{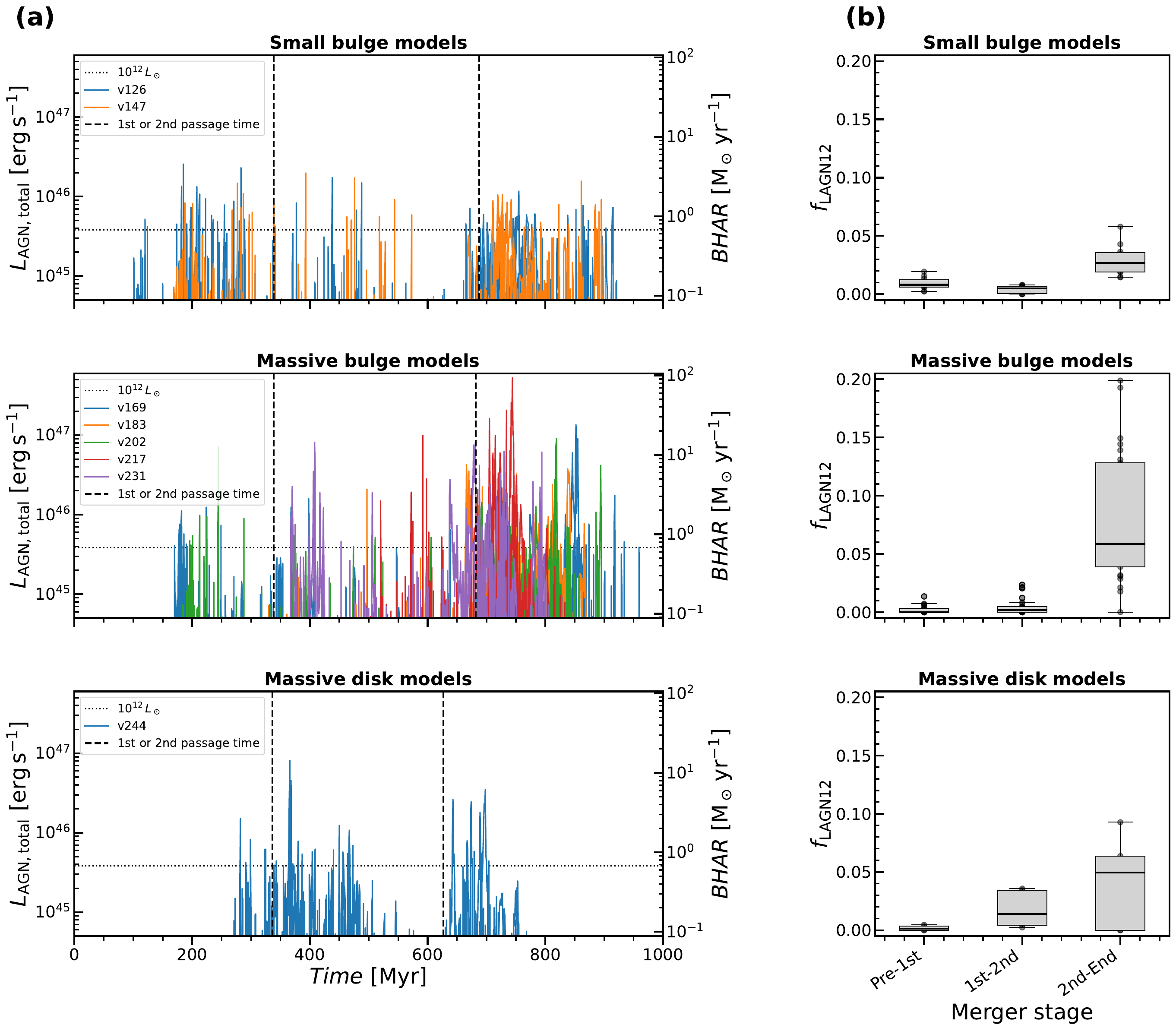}}
    \caption{(a) Evolution of the total AGN luminosity, $L_{\rm AGN,tot}=L_{\rm AGN,1}+L_{\rm AGN,2}$, in all merger models.
    The right axes show the corresponding total SMBH accretion rates (BHAR) estimated with the CND model, using $L_{\rm AGN,tot}=0.1\dot{M}_{\rm BH,tot}c^2$, where $\dot{M}_{\rm BH,tot}=\dot{M}_{\rm BH,1}+\dot{M}_{\rm BH,2}$. (b) Distributions of the luminous AGN duty cycle, $f_{L_{\rm AGN}12}=T(L_{\rm AGN,tot}>10^{12}L_\odot;\,\mathrm{stage})/T_{\rm stage}$, before the first pericentric passage (Pre-1st), between the first and second passages (1st-2nd), and from the second passage to the end of the simulation (2nd-End).
    The time above the luminosity threshold is normalized by the duration of each stage in each simulation.
    In both panels, the top, middle, and bottom rows show the \textbf{Small bulge}, \textbf{Massive bulge}, and \textbf{Massive disk models}, respectively.}
    \label{fig:Lagn}
\end{figure*}

\begin{figure*}
    \centering
    {\includegraphics[width=1.0\linewidth]{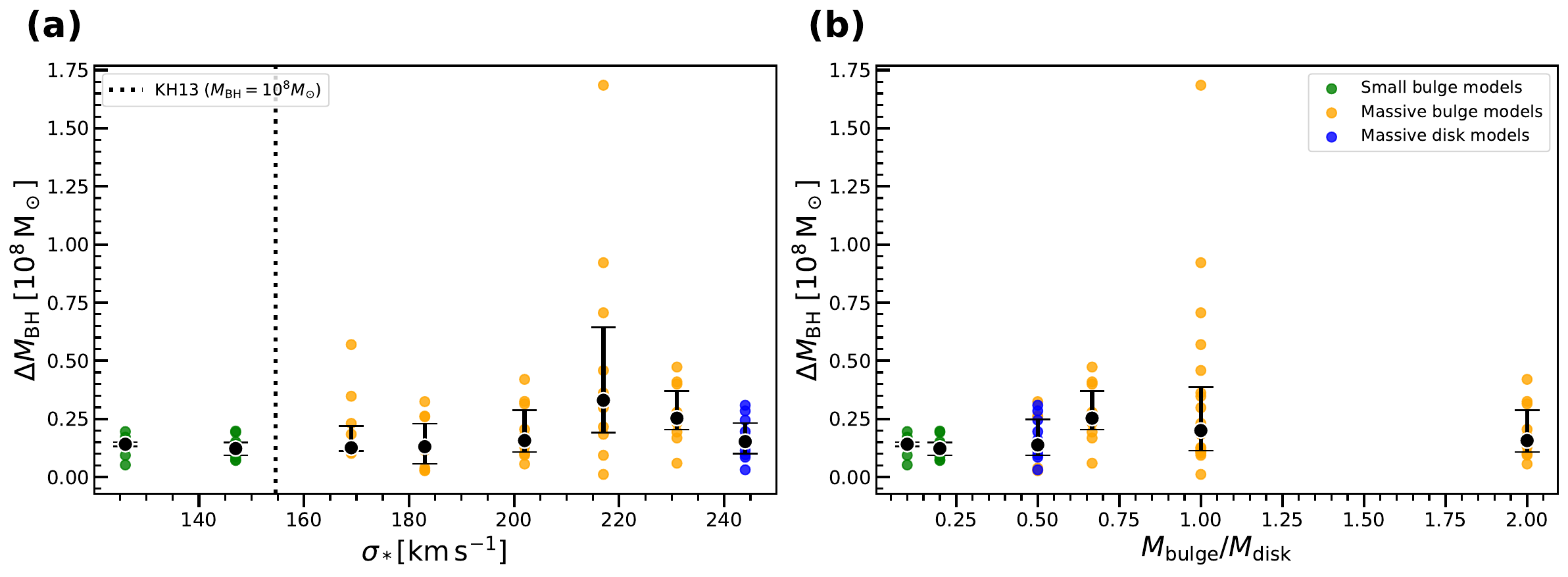}}
    \caption{SMBH mass growth, $\Delta M_{\rm BH}$, estimated with the CND model as a function of the progenitor stellar velocity dispersion, $\sigma_*$ (a), and bulge-to-disk mass ratio, $M_{\rm bulge}/M_{\rm disk}$ (b).
    We integrate the accretion rate at 1 pc over the entire merger simulation, including the period before the first pericentric passage.
    Each colored symbol represents one SMBH.
    Green, orange, and blue symbols show the \textbf{Small bulge}, \textbf{Massive bulge}, and \textbf{Massive disk models}, respectively.
    Black circles show the medians, and the error bars span the 25th to 75th percentiles at each sampled horizontal-axis value.
    The vertical dotted line in panel (a) marks the stellar velocity dispersion corresponding to $M_{\rm BH}=10^8\,M_\odot$ in the local relation of \citet{kormendy2013}.}
    \label{fig:SMBH_evolution}
\end{figure*}

Figure~\ref{fig:Lagn}(a) shows the evolution of the total AGN luminosity.
The \textbf{Small bulge models} show AGN activity both before the first pericentric passage and after the second passage.
In the \textbf{Massive bulge models}, the strongest activity generally occurs after the second passage.
The \textbf{Massive disk models} also show activity after the first pericentric passage and the second pericentric passage.
Thus, the timing of AGN activity depends on the galactic potential.

Figure~\ref{fig:Lagn}(b) shows the luminous AGN duty cycle, defined as

\begin{equation}
    f_{L_{\rm AGN12}} = \frac{T\left(L_{\rm AGN,tot}>10^{12}L_{\odot};\,
    {\rm stage}\right)}{T_{\rm stage}},
    \label{eq:agn_stage_duty_cycle}
\end{equation}

where $T(L_{\rm AGN,tot}>10^{12}L_{\odot};\,{\rm stage})$ is the total time during which $L_{\rm AGN,tot}>10^{12}L_{\odot}$ in each merger stage, and $T_{\rm stage}$ is the duration of that stage. We calculated this fraction separately before the first pericentric passage, between the first and second passages, and from the second passage to the end of the simulation.

All three model categories have higher median duty cycles after the second passage.
The \textbf{Massive bulge models} have the highest median during this stage, although individual values vary widely and the distributions overlap among the categories.
The \textbf{Massive disk models} also show an increase between the first and second passages, consistent with their earlier activity in Figure~\ref{fig:Lagn}(a).
Luminous AGN activity therefore occupies a larger fraction of the late merger stage, while its timing and duration depend on the galactic potential.

These differences are related to the nuclear gas distributions in Figure~\ref{fig:gas1st2nd}.
As described in Section~\ref{sec:gas-surface-density}, we compared the distributions one rotation period at the initial disk scale radius after each passage to allow for the delayed nuclear response.
After the first passage, some \textbf{Massive bulge models}, including v217, retain approximately axisymmetric nuclear gas disks within the bulge scale (Figure~\ref{fig:gas1st2nd}(a)).
These disks suggest that the bulge can preserve nuclear gas during the early merger stages and leave gas available for later accretion.
In contrast, the \textbf{Massive disk models} show strongly disturbed nuclear gas disks and non-axisymmetric structures after the first pericentric passage (Figure~\ref{fig:gas1st2nd}(a)).
These structures may drive gas transport earlier in the merger, consistent with the AGN activity after the first passage in these models.\par

The \textbf{Small bulge models} also show AGN activity before the first pericentric passage (Figure \ref{fig:Lagn}(a)), and they have the highest median luminous AGN duty cycle among the three categories in this stage (Figure \ref{fig:Lagn}(b)). 
For most of this stage, the two galaxies are still widely separated (Figure \ref{fig:bhdis}), so this early activity is likely driven by internal processes rather than by the encounter.
The \textbf{Small bulge} progenitors develop clumpy, non-axisymmetric structures in isolation (Figure \ref{fig:disk}), and their accretion before 300 Myr, i.e., before the first pericentric passage, is nonzero, whereas it is zero in \textbf{v183}, \textbf{v217}, and \textbf{v231} (Table \ref{tab:merger}). 
This is consistent with gas inflow driven by internal disk instabilities, although we do not analyze the inflow mechanism in detail.\par

\subsection{SMBH Growth during Galaxy Mergers}
\label{sec:SMBH-evolution}

We estimated the SMBH mass growth, $\Delta M_{\rm BH}$, by integrating the accretion rate at 1 pc over the entire merger simulation, including the period before the first pericentric passage.
We calculated this accretion rate using the CND model in post-processing, with snapshots sampled at 1 Myr intervals.
Figure~\ref{fig:SMBH_evolution} shows the mass growth as a function of the progenitor stellar velocity dispersion, $\sigma_*$ (panel (a); $\sigma_{z*}$ in Table 1), and bulge-to-disk mass ratio, $M_{\rm bulge}/M_{\rm disk}$ (panel (b)).
Black circles show the medians, and the error bars span the 25th to 75th percentiles.
The vertical dotted line marks the velocity dispersion corresponding to $M_{\rm BH}=10^8\,M_\odot$ in the local relation of \citet{kormendy2013}.
The amount of SMBH mass growth depends on the adopted $C_{\rm sf}$, but the qualitative dependence on $M_{\rm bulge}/M_{\rm disk}$ remains similar over the tested range of $C_{\rm sf}$ (Appendix~\ref{sec-app:Csf_dependence}). 
Here, we compare models using the same CND parameters and quote values for the fiducial $C_{\rm sf} = 10^{-6}\,{\rm yr^{-1}}$.

In Figure~\ref{fig:SMBH_evolution}(a), the v217 models have the highest median SMBH mass growth, $\Delta M_{\rm BH} = 3.3 \times 10^7\,M_\odot$, compared with $1.2\times 10^7$--$1.6 \times 10^7\,M_\odot$ for the models with lower stellar velocity dispersions. 
However, the mass growth varies widely within this group. 
The \textbf{Massive disk models} (v244) have a lower median ($1.5 \times 10^7\,M_\odot$) despite their higher stellar velocity dispersion. 
We therefore find no monotonic increase in SMBH mass growth with stellar velocity dispersion.

In Figure~\ref{fig:SMBH_evolution}(b), the median SMBH mass growth is $2.5 \times 10^7\,M_\odot$ at $M_{\rm bulge}/M_{\rm disk} = 2/3$ and $2.0 \times 10^7\,M_\odot$ at $M_{\rm bulge}/M_{\rm disk} = 1$, higher than the $1.2\times10^7$--$1.4 \times 10^7\,M_\odot$ in the \textbf{Small bulge models}. 
At $M_{\rm bulge}/M_{\rm disk} = 1$, the mass growth shows a large scatter: three SMBHs grow by more than three times the median, and one reaches $\Delta M_{\rm BH} = 1.7 \times 10^8\,M_\odot$. 
Each value of $M_{\rm bulge}/M_{\rm disk}$ corresponds to only one or two progenitor models, which also differ in their stellar masses, and the initial pericentric distance varies within each group. The bulge-to-disk mass ratio alone therefore does not determine the SMBH growth.

At $M_{\rm bulge}/M_{\rm disk}=1$, the maximum total gas mass accreted onto a sink particle at 90 pc is no more than twice the median (Figure~\ref{fig:sink_accretion}(b)), whereas the SMBH mass growth in some models exceeds three times the median.
Figure~\ref{fig:sink_accretion}(a) also shows the largest scatter in the accretion rate averaged around the peak at this mass ratio.
In the adopted CND model, rapid gas supply increases the CND gas surface density and hence the SMBH accretion rate.
Differences in the strength of rapid gas inflow can therefore contribute to the scatter in SMBH mass growth.
Some models with massive bulges retain nuclear gas until the late merger stages, when strong perturbations trigger rapid gas supply (Section~\ref{sec:lagn}).
A massive bulge can therefore help SMBH growth in some mergers, but does not always lead to greater growth.

\section{discussion}
\label{sec:discuss}

\subsection{Local ULIRGs}

Many local ULIRGs show signs of galaxy interactions and mergers \citep{sanders1988}.
In the conventional picture, gas-rich major mergers trigger intense starbursts during the early stages, followed by luminous AGN activity during the late stages \citep{hopkins2008b}.
Recent observations also show that many local ULIRGs are in the late stages of mergers \citep{yamada2023}.
In our models, AGN activity generally becomes strongest after the second pericentric passage, when enhanced star formation also occurs.\par

Among the three model categories, the \textbf{Massive bulge models} show the highest median luminous AGN duty cycle and the highest mean SFR after the second pericentric passage (Figures~\ref{fig:Lagn}(b) and \ref{fig:sfr}).
However, the duty cycle distributions overlap among the categories.
These results suggest that the central stellar potential, as well as the merger stage, can affect both star formation and luminous AGN activity.
The central stellar structure may therefore be an important factor when interpreting the star formation and AGN activity of local merging ULIRGs.\par

Our models represent mergers of gas-rich galaxies at cosmic noon and were not designed to reproduce local ULIRGs.
Testing this possibility quantitatively requires simulations with galaxy properties appropriate for the low-redshift universe.\par

\subsection{Scope and Limitations of Our Models}
Our results may depend on the adopted feedback model.
We treated the feedback efficiency as a subgrid parameter and adopted $\eta_{\rm AGN}=0.2\%$, following \citet{kawaguchi2020}.
This is comparable to values used in previous simulations \citep[e.g.,][]{matteo2005}.
Changing the feedback efficiency would affect gas accretion and the resulting SMBH growth.
Since we used the same feedback model in all simulations, the differences among the models mainly reflect differences in the host galaxy structure.
The dependence on AGN feedback efficiency is beyond the scope of this study.

The merger simulations measure gas accretion onto sink particles, while the CND model estimates SMBH accretion at 1 pc in post-processing.
We updated the SMBH mass during the CND calculation, but did not apply the resulting accretion history to the merger simulation on the fly.
AGN feedback in the merger simulation depends on sink accretion, as given by Equation~\eqref{eq:Eej,agn}.
Appendix~\ref{sec-app:Csf_dependence} examines the dependence on the CND star formation coefficient.
A smaller $C_{\rm sf}$ gives greater integrated SMBH growth, but the qualitative trends remain similar for the three values tested.

We considered only coplanar prograde, nearly parabolic orbits, which are expected to produce strong tidal perturbations \citep{toomre1972,barnes2016}.
Even in the coplanar case, a massive bulge can help maintain a high nuclear gas surface density.
In non-coplanar encounters, which produce weaker tidal perturbations, gas may be retained more easily. 
On the other hand, retrograde encounters may produce stronger gas orbit crossing, potentially enhancing gas accretion.
More generally, orbital parameters affect merger timescales and the tidal response of the disks \citep{lotz2008}.
The dependence of SMBH growth on the bulge-to-disk mass ratio may therefore differ for other orbits.
Thus, more general merger orbits remain to be investigated.

The sink particles evolve under resolved gravitational interactions, and we do not apply a subgrid correction for dynamical friction. 
Gravitational softening limits the dynamical friction captured at small separations. 
Subgrid models include a correction for this unresolved contribution \citep[e.g.,][]{tremmel2015, chen2022, genina2024, keitaanranta2026}. 
We have not compared our sink trajectories with those obtained using such models. 
The sink orbital decay and the timing of nuclear gas inflow therefore remain subject to this limitation.

Our simulations stop when the sink particles satisfy the adopted binary formation criteria and do not follow their subsequent evolution.
Dedicated models can follow SMBH binary evolution together with gas accretion and feedback to smaller separations \citep{liao2023, li2025}.
Continued accretion can further increase the SMBH masses, while feedback and interactions between the binary and surrounding stars may alter the central stellar kinematics.
These processes may therefore change the remnant's position in the $M_{\rm BH}$--$\sigma$ plane.
Our results should thus be interpreted as the SMBH properties at the adopted stopping time, rather than those of the final merger remnant.

\section{conclusions}
\label{sec:concl}

We performed 40 galaxy--galaxy merger simulations with various stellar potentials to examine how the stellar structure of the progenitors affects nuclear gas inflow and SMBH growth.
We divided the progenitor models into three categories: \textbf{Small bulge}, \textbf{Massive bulge}, and \textbf{Massive disk models}. 
We find that some models with massive bulges retain cold nuclear gas disks during the early merger stages.
The bulge potential can help preserve these disks until later passages, when gas-rich galactic nuclei merge \citep{yutani2022}.
When the pericentric distance becomes smaller than the bulge scale, the companion galaxy strongly perturbs the nuclear gas disk and can trigger rapid nuclear gas inflow.

We estimated SMBH growth using the CND model in post-processing.
We updated the SMBH mass during this calculation, but did not apply the resulting accretion history to the merger simulation on the fly.
We find no monotonic increase in SMBH mass growth with the bulge-to-disk mass ratio.
The median growth at $M_{\rm bulge}/M_{\rm disk}=2/3$ and 1 is slightly higher than at the other sampled ratios and higher than in the \textbf{Small bulge models}.
At $M_{\rm bulge}/M_{\rm disk}=1$, the SMBH mass growth shows a large scatter, with some models growing by more than three times the median mass increase.
In contrast, the maximum total gas mass accreted onto a sink particle at 90 pc is no more than twice the median at this ratio.
The accretion rate averaged around the peak also shows the largest scatter at this ratio.
In the adopted CND model, rapid gas supply increases the CND gas surface density and hence the SMBH accretion rate.
Differences in the strength of rapid gas inflow can therefore contribute to the scatter in SMBH mass growth.
A massive bulge can thus help SMBH growth in some mergers, but a larger bulge-to-disk mass ratio does not always lead to greater growth.\par

\begin{acknowledgments}
We thank the referee for their thoughtful comments and for taking the time to carefully review our manuscript. We thank Shenli Tang and Susanne Aalto for helpful discussions on the evolution of the cold dense gas fraction during galaxy mergers.\par

The computations were carried out using ATERUI III in the Center for  Computational Astrophysics (CfCA), National Astronomical Observatory of Japan, and Yukawa-21 at the Yukawa Institute Computer Facility.
This work was supported by JSPS KAKENHI Grant Numbers JP26KJ0219 (NY), JP24K07095 (TRS), JP25H00664 (TRS), JP26K00744 (TRS).\par

We used OpenAI's ChatGPT to help revise parts of the manuscript and to improve the English.
We checked all AI-assisted text for scientific accuracy and revised it as needed.
We take full responsibility for the final manuscript.\par
\end{acknowledgments}

%



\software{ASURA \citep{saitoh2008, saitoh2013}, 
          CELib \citep{saitoh2017}, 
          Phantom-GRAPE \citep{tanikawa2013},
          AGAMA \citep{vasiliev2019}, 
          COLOSSUS \citep{diemer2018},
          PEGASE \citep{fioc1999}, 
          Cloudy version 13.05 \citep{ferland2013}}


\appendix

\section{Numerical Resolution Test}
\label{sec-app:resolution}

We performed additional simulations at higher numerical resolutions to examine how nuclear gas inflow depends on the gravitational softening lengths and particle masses.
We used \modelname{217}{25} as a representative model.
In the fiducial simulation, the softening lengths of the SMBH, DM, bulge, stellar disk, and gas particles were 30, 800, 120, 120, and 80 pc, respectively.
The sink accretion radius was $r_{\rm acc}=3\epsilon_{\rm sink}=90$ pc.
We performed two additional simulations.
In the small-softening model, we reduced the softening lengths while keeping the particle masses unchanged.
The softening lengths of the SMBH, DM, bulge, stellar disk, and gas particles were 22.5, 600, 90, 90, and 60 pc, respectively.
The sink accretion radius was therefore 67.5 pc.
This model tests the effect of spatial resolution at a fixed mass resolution.
In the high-resolution model, we improved both the spatial and mass resolutions.
The softening lengths of the SMBH, DM, bulge, stellar disk, and gas particles were 20, 385, 60, 60, and 55 pc, respectively, giving a sink accretion radius of 60 pc.
The DM, bulge, stellar disk, and gas particle masses were reduced from $4.0\times10^6$, $9.0\times10^4$, $9.0\times10^4$, and $4.0\times10^4\,M_\odot$ in the fiducial model to $1.0\times10^6$, $2.25\times10^4$, $2.25\times10^4$, and $2.0\times10^4\,M_\odot$, respectively.
The mass resolution was therefore improved by a factor of four for DM and stars and by a factor of two for gas.\par

\begin{figure}
    \centering
    {\includegraphics[width=1.0\linewidth]{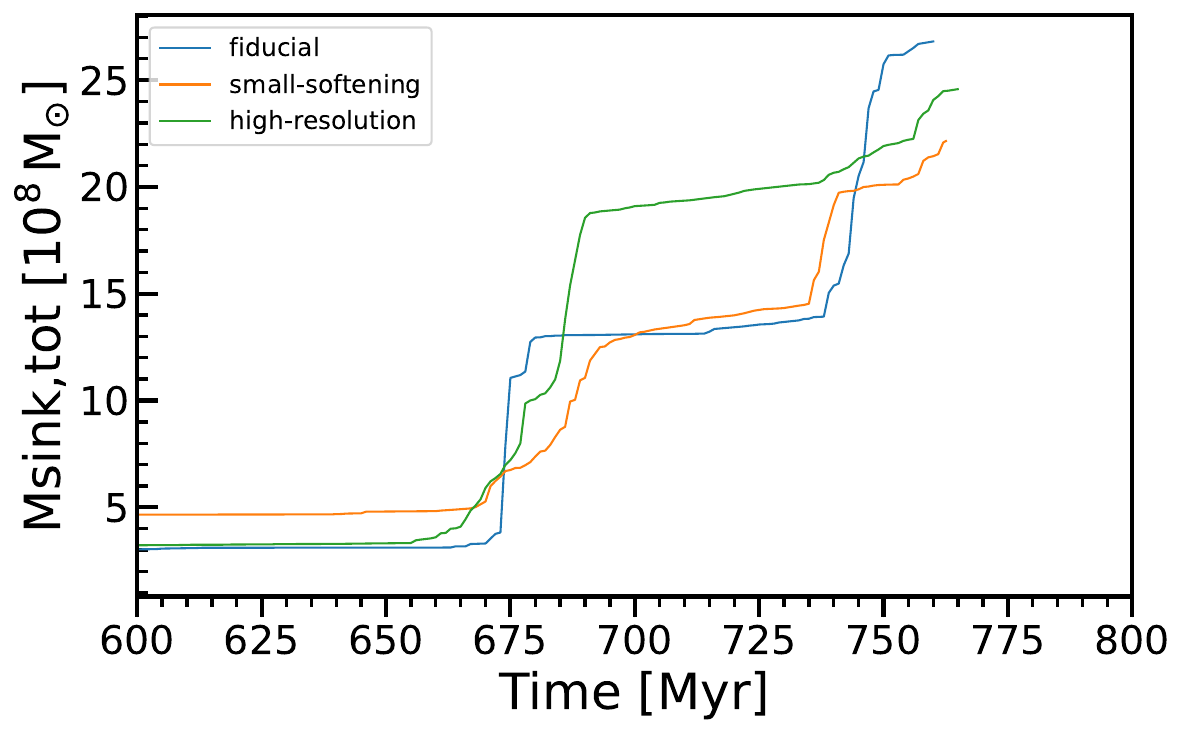}}
    \caption{Numerical resolution test for \modelname{217}{25}.
    The curves show the total sink mass, $M_{\rm sink,tot}=M_{\rm sink,1}+M_{\rm sink,2}$, in the fiducial (blue), small-softening (orange), and high-resolution (green) simulations.
    The small-softening model uses smaller softening lengths with the same particle masses.
    The high-resolution model uses both smaller softening lengths and smaller particle masses.
    The sink accretion radius is $r_{\rm acc}=3\epsilon_{\rm sink}$, giving 90, 67.5, and 60 pc in the fiducial, small-softening, and high-resolution models, respectively.}
    \label{fig-app:msink}
\end{figure}

Figure~\ref{fig-app:msink} shows the evolution of the total sink mass, $M_{\rm sink,tot}=M_{\rm sink,1}+M_{\rm sink,2}$, in the three simulations.
All three show substantial sink mass growth during the late merger stages, even when the accretion radius is reduced from 90 to 60 pc.
Although the timing and strength of individual accretion episodes differ, the final total sink masses in the small-softening and high-resolution simulations differ from the fiducial value by less than 18\%.
These results suggest that the detailed accretion history depends on numerical resolution, while the overall nuclear gas supply history remains similar across the tested resolutions.\par

\section{Dependence of SMBH Growth on the CND Star Formation Coefficient}
\label{sec-app:Csf_dependence}

\begin{figure}
    \centering
    {\includegraphics[width=1.0\linewidth]{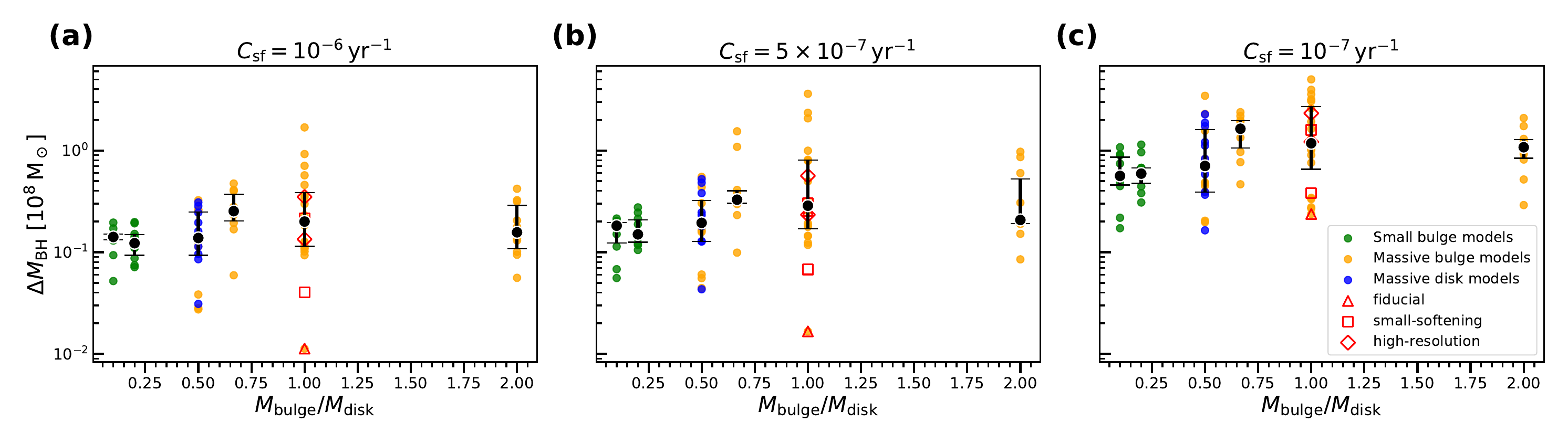}}
    \caption{Dependence of SMBH mass growth on the CND star formation coefficient: $C_{\rm sf}=10^{-6}$ (a), $5\times10^{-7}$ (b), and $10^{-7}\,{\rm yr}^{-1}$ (c).
    The gas supply histories and other CND parameters are the same in all three panels.
    Each point shows the mass growth of one SMBH, $\Delta M_{\rm BH}$, integrated over the entire merger simulation, including the period before the first pericentric passage.
    Green, orange, and blue points show the \textbf{Small bulge}, \textbf{Massive bulge}, and \textbf{Massive disk models}, respectively.
    Red open triangles, squares, and diamonds show the fiducial, small-softening, and high-resolution simulations of \modelname{217}{25}, respectively.
    Black circles show the medians at each bulge-to-disk mass ratio, and the error bars span the 25th to 75th percentiles.
    The additional resolution simulations are not included in these statistics.}
    \label{fig-app:csf_dependence}
\end{figure}

We examined how SMBH mass growth depends on the star formation coefficient, $C_{\rm sf}$, in the CND model.
We repeated the post-processing with $C_{\rm sf}=10^{-6}$(fiducial), $5\times10^{-7}$, and $10^{-7}\,{\rm yr}^{-1}$, using the same gas supply histories and keeping the other CND parameters fixed.
Figure~\ref{fig-app:csf_dependence} shows the resulting SMBH mass growth as a function of $M_{\rm bulge}/M_{\rm disk}$.
As in Section~\ref{sec:SMBH-evolution}, we integrated the SMBH accretion rate over the entire merger simulation.

We find greater SMBH mass growth at smaller $C_{\rm sf}$.
The CND star formation rate is ${\rm SFR}_{\rm CND}=C_{\rm sf}M_{\rm gas}(<r_{\rm acc})$.
A smaller $C_{\rm sf}$ reduces gas consumption by star formation and leaves more gas available for SMBH accretion.
At fixed gas surface density and SMBH mass, the instantaneous accretion rate is proportional to $C_{\rm sf}$.
However, the CND gas mass also evolves with time.
In our calculations, the reduced gas consumption leaves more gas available over the merger, so the integrated SMBH mass growth increases as $C_{\rm sf}$ decreases.

The dependence on $M_{\rm bulge}/M_{\rm disk}$ is qualitatively similar for all three values of $C_{\rm sf}$.
Models with $M_{\rm bulge}/M_{\rm disk}=1$ include those with the largest SMBH mass growth, while the median growth is highest at $M_{\rm bulge}/M_{\rm disk}=2/3$.
In all three cases, the growth varies widely at a fixed mass ratio and does not increase monotonically with $M_{\rm bulge}/M_{\rm disk}$.
Thus, $C_{\rm sf}$ affects the amount of SMBH growth, but some models with massive bulges show efficient growth throughout the tested range.

\bibliography{yutani26}{}

@ARTICLE{keitaanranta2026,
       author = {{Keitaanranta}, Atte and {Johansson}, Peter H. and {Rawlings}, Alexander and {Tuominen}, Toni and {Rantala}, Antti and {Naab}, Thorsten and {Liao}, Shihong and {Reinoso}, Basti{\'a}n},
        title = "{Rapid sinking and efficient mergers of supermassive black holes in compact high-redshift galaxies}",
      journal = {\mnras},
         year = 2026,
        month = jun,
       volume = {549},
       number = {1},
          eid = {stag756},
        pages = {stag756},
          doi = {10.1093/mnras/stag756},
archivePrefix = {arXiv},
       eprint = {2512.11665},
 primaryClass = {astro-ph.GA},
       adsurl = {https://scixplorer.org/abs/2026MNRAS.549ag756K}
}

@ARTICLE{callegari2009,
       author = {{Callegari}, Simone and {Mayer}, Lucio and {Kazantzidis}, Stelios and {Colpi}, Monica and {Governato}, Fabio and {Quinn}, Thomas and {Wadsley}, James},
        title = "{Pairing of Supermassive Black Holes in Unequal-Mass Galaxy Mergers}",
      journal = {\apjl},
         year = 2009,
        month = may,
       volume = {696},
       number = {1},
        pages = {L89-L92},
          doi = {10.1088/0004-637X/696/1/L89},
archivePrefix = {arXiv},
       eprint = {0811.0615},
 primaryClass = {astro-ph},
       adsurl = {https://scixplorer.org/abs/2009ApJ...696L..89C}
}

@ARTICLE{lotz2008,
       author = {{Lotz}, Jennifer M. and {Jonsson}, Patrik and {Cox}, T.~J. and {Primack}, Joel R.},
        title = "{Galaxy merger morphologies and time-scales from simulations of equal-mass gas-rich disc mergers}",
      journal = {\mnras},
         year = 2008,
        month = dec,
       volume = {391},
       number = {3},
        pages = {1137-1162},
          doi = {10.1111/j.1365-2966.2008.14004.x},
archivePrefix = {arXiv},
       eprint = {0805.1246},
 primaryClass = {astro-ph},
       adsurl = {https://scixplorer.org/abs/2008MNRAS.391.1137L}
}

@ARTICLE{tremmel2015,
       author = {{Tremmel}, M. and {Governato}, F. and {Volonteri}, M. and {Quinn}, T.~R.},
        title = "{Off the beaten path: a new approach to realistically model the orbital decay of supermassive black holes in galaxy formation simulations}",
      journal = {\mnras},
         year = 2015,
        month = aug,
       volume = {451},
       number = {2},
        pages = {1868-1874},
          doi = {10.1093/mnras/stv1060},
archivePrefix = {arXiv},
       eprint = {1501.07609},
 primaryClass = {astro-ph.GA},
       adsurl = {https://ui.adsabs.harvard.edu/abs/2015MNRAS.451.1868T}
}

@ARTICLE{genina2024,
       author = {{Genina}, Anna and {Springel}, Volker and {Rantala}, Antti},
        title = "{A calibrated model for N-body dynamical friction acting on supermassive black holes}",
      journal = {\mnras},
         year = 2024,
        month = oct,
       volume = {534},
       number = {1},
        pages = {957-977},
          doi = {10.1093/mnras/stae2144},
archivePrefix = {arXiv},
       eprint = {2405.08870},
 primaryClass = {astro-ph.GA},
       adsurl = {https://ui.adsabs.harvard.edu/abs/2024MNRAS.534..957G}
}

@ARTICLE{chen2022,
       author = {{Chen}, Nianyi and {Ni}, Yueying and {Tremmel}, Michael and {Di Matteo}, Tiziana and {Bird}, Simeon and {DeGraf}, Colin and {Feng}, Yu},
        title = "{Dynamical friction modelling of massive black holes in cosmological simulations and effects on merger rate predictions}",
      journal = {\mnras},
         year = 2022,
        month = feb,
       volume = {510},
       number = {1},
        pages = {531-550},
          doi = {10.1093/mnras/stab3411},
archivePrefix = {arXiv},
       eprint = {2104.00021},
 primaryClass = {astro-ph.GA},
       adsurl = {https://ui.adsabs.harvard.edu/abs/2022MNRAS.510..531C}
}

@ARTICLE{liao2023,
       author = {{Liao}, Shihong and {Johansson}, Peter H. and {Mannerkoski}, Matias and {Irodotou}, Dimitrios and {Rizzuto}, Francesco Paolo and {McAlpine}, Stuart and {Rantala}, Antti and {Rawlings}, Alexander and {Sawala}, Till},
        title = "{Modelling the accretion and feedback of supermassive black hole binaries in gas-rich galaxy mergers}",
      journal = {\mnras},
         year = 2023,
        month = apr,
       volume = {520},
       number = {3},
        pages = {4463-4489},
          doi = {10.1093/mnras/stad412},
archivePrefix = {arXiv},
       eprint = {2211.11788},
 primaryClass = {astro-ph.GA},
       adsurl = {https://ui.adsabs.harvard.edu/abs/2023MNRAS.520.4463L}
}

@ARTICLE{li2025,
       author = {{Li}, Kunyang and {Volonteri}, Marta and {Dubois}, Yohan and {Beckmann}, Ricarda and {Trebitsch}, Maxime},
        title = "{RAMCOAL: Tracking on-the-fly massive black hole binary evolution and coalescence in galaxy simulations}",
      journal = {\aap},
         year = 2025,
        month = sep,
       volume = {701},
          eid = {A232},
        pages = {A232},
          doi = {10.1051/0004-6361/202452562},
archivePrefix = {arXiv},
       eprint = {2410.07856},
 primaryClass = {astro-ph.GA},
       adsurl = {https://ui.adsabs.harvard.edu/abs/2025A&A...701A.232L}
}

@ARTICLE{sanders2021,
       author = {{Sanders}, Ryan L. and {Shapley}, Alice E. and {Jones}, Tucker and {Reddy}, Naveen A. and {Kriek}, Mariska and {Siana}, Brian and {Coil}, Alison L. and {Mobasher}, Bahram and {Shivaei}, Irene and {Dav{\'e}}, Romeel and {Azadi}, Mojegan and {Price}, Sedona H. and {Leung}, Gene and {Freeman}, William R. and {Fetherolf}, Tara and {de Groot}, Laura and {Zick}, Tom and {Barro}, Guillermo},
        title = "{The MOSDEF Survey: The Evolution of the Mass-Metallicity Relation from z = 0 to z 3.3}",
      journal = {\apj},
         year = 2021,
        month = jun,
       volume = {914},
       number = {1},
          eid = {19},
        pages = {19},
          doi = {10.3847/1538-4357/abf4c1},
archivePrefix = {arXiv},
       eprint = {2009.07292},
 primaryClass = {astro-ph.GA},
       adsurl = {https://ui.adsabs.harvard.edu/abs/2021ApJ...914...19S}
}

@ARTICLE{heckman2014,
       author = {{Heckman}, Timothy M. and {Best}, Philip N.},
        title = "{The Coevolution of Galaxies and Supermassive Black Holes: Insights from Surveys of the Contemporary Universe}",
      journal = {\araa},
         year = 2014,
        month = aug,
       volume = {52},
        pages = {589-660},
          doi = {10.1146/annurev-astro-081913-035722},
archivePrefix = {arXiv},
       eprint = {1403.4620},
 primaryClass = {astro-ph.GA},
       adsurl = {https://ui.adsabs.harvard.edu/abs/2014ARA&A..52..589H}
}

@ARTICLE{madau2014,
       author = {{Madau}, Piero and {Dickinson}, Mark},
        title = "{Cosmic Star-Formation History}",
      journal = {\araa},
         year = 2014,
        month = aug,
       volume = {52},
        pages = {415-486},
          doi = {10.1146/annurev-astro-081811-125615},
archivePrefix = {arXiv},
       eprint = {1403.0007},
 primaryClass = {astro-ph.CO},
       adsurl = {https://ui.adsabs.harvard.edu/abs/2014ARA&A..52..415M}
}

@ARTICLE{kim2011,
       author = {{Kim}, Ji-hoon and {Wise}, John H. and {Alvarez}, Marcelo A. and {Abel}, Tom},
        title = "{Galaxy Formation with Self-consistently Modeled Stars and Massive Black Holes. I. Feedback-regulated Star Formation and Black Hole Growth}",
      journal = {\apj},
         year = 2011,
        month = sep,
       volume = {738},
       number = {1},
          eid = {54},
        pages = {54},
          doi = {10.1088/0004-637X/738/1/54},
archivePrefix = {arXiv},
       eprint = {1106.4007},
 primaryClass = {astro-ph.GA},
       adsurl = {https://ui.adsabs.harvard.edu/abs/2011ApJ...738...54K}
}

@ARTICLE{johansson2009,
       author = {{Johansson}, Peter H. and {Naab}, Thorsten and {Burkert}, Andreas},
        title = "{Equal- and Unequal-Mass Mergers of Disk and Elliptical Galaxies with Black Holes}",
      journal = {\apj},
         year = 2009,
        month = jan,
       volume = {690},
       number = {1},
        pages = {802-821},
          doi = {10.1088/0004-637X/690/1/802},
archivePrefix = {arXiv},
       eprint = {0802.0210},
 primaryClass = {astro-ph},
       adsurl = {https://ui.adsabs.harvard.edu/abs/2009ApJ...690..802J}
}

@ARTICLE{monaghan1985,
       author = {{Monaghan}, J.~J. and {Lattanzio}, J.~C.},
        title = "{A refined particle method for astrophysical problems}",
      journal = {\aap},
         year = 1985,
        month = aug,
       volume = {149},
       number = {1},
        pages = {135-143},
       adsurl = {https://ui.adsabs.harvard.edu/abs/1985A&A...149..135M}
}

@ARTICLE{haring2004,
       author = {{H{\"a}ring}, Nadine and {Rix}, Hans-Walter},
        title = "{On the Black Hole Mass-Bulge Mass Relation}",
      journal = {\apjl},
         year = 2004,
        month = apr,
       volume = {604},
       number = {2},
        pages = {L89-L92},
          doi = {10.1086/383567},
archivePrefix = {arXiv},
       eprint = {astro-ph/0402376},
 primaryClass = {astro-ph},
       adsurl = {https://ui.adsabs.harvard.edu/abs/2004ApJ...604L..89H}
}

@ARTICLE{dubinski1996,
       author = {{Dubinski}, John and {Mihos}, J. Christopher and {Hernquist}, Lars},
        title = "{Using Tidal Tails to Probe Dark Matter Halos}",
      journal = {\apj},
         year = 1996,
        month = may,
       volume = {462},
        pages = {576},
          doi = {10.1086/177174},
archivePrefix = {arXiv},
       eprint = {astro-ph/9509010},
 primaryClass = {astro-ph},
       adsurl = {https://ui.adsabs.harvard.edu/abs/1996ApJ...462..576D}
}

@ARTICLE{ferland2013,
       author = {{Ferland}, G.~J. and {Porter}, R.~L. and {van Hoof}, P.~A.~M. and {Williams}, R.~J.~R. and {Abel}, N.~P. and {Lykins}, M.~L. and {Shaw}, G. and {Henney}, W.~J. and {Stancil}, P.~C.},
        title = "{The 2013 Release of Cloudy}",
      journal = {\rmxaa},
         year = 2013,
        month = apr,
       volume = {49},
        pages = {137-163},
          doi = {10.48550/arXiv.1302.4485},
archivePrefix = {arXiv},
       eprint = {1302.4485},
 primaryClass = {astro-ph.GA},
       adsurl = {https://ui.adsabs.harvard.edu/abs/2013RMxAA..49..137F}
}

@ARTICLE{yoshida2026,
       author = {{Yoshida}, Taketo and {Nagao}, Tohru and {Toba}, Yoshiki and {Yutani}, Naomichi and {Bohn}, Thomas and {Shibata}, Kohei and {Tamada}, Nozomu},
        title = "{Dense Ionized Outflow with Five Narrow Components in a Dust-obscured Galaxy}",
      journal = {\apj},
         year = 2026,
        month = may,
       volume = {1003},
       number = {1},
          eid = {44},
        pages = {44},
          doi = {10.3847/1538-4357/ae6256},
archivePrefix = {arXiv},
       eprint = {2604.16822},
 primaryClass = {astro-ph.GA},
       adsurl = {https://scixplorer.org/abs/2026ApJ..1003...44Y}
}

@ARTICLE{yutani2024,
       author = {{Yutani}, Naomichi and {Toba}, Yoshiki and {Wada}, Keiichi},
        title = "{Apparent Effect of Dust Extinction on the Observed Outflow Velocity of Ionized Gas in Galaxy Mergers}",
      journal = {\apj},
         year = 2024,
        month = jan,
       volume = {961},
       number = {1},
          eid = {68},
        pages = {68},
          doi = {10.3847/1538-4357/ad0dfc},
archivePrefix = {arXiv},
       eprint = {2311.11245},
 primaryClass = {astro-ph.GA},
       adsurl = {https://ui.adsabs.harvard.edu/abs/2024ApJ...961...68Y}
}

@ARTICLE{mo1998,
       author = {{Mo}, H.~J. and {Mao}, Shude and {White}, Simon D.~M.},
        title = "{The formation of galactic discs}",
      journal = {\mnras},
         year = 1998,
        month = apr,
       volume = {295},
       number = {2},
        pages = {319-336},
          doi = {10.1046/j.1365-8711.1998.01227.x},
archivePrefix = {arXiv},
       eprint = {astro-ph/9707093},
 primaryClass = {astro-ph},
       adsurl = {https://ui.adsabs.harvard.edu/abs/1998MNRAS.295..319M}
}

@ARTICLE{springel1999,
       author = {{Springel}, Volker and {White}, Simon D.~M.},
        title = "{Tidal tails in cold dark matter cosmologies}",
      journal = {\mnras},
         year = 1999,
        month = jul,
       volume = {307},
       number = {1},
        pages = {162-178},
          doi = {10.1046/j.1365-8711.1999.02613.x},
archivePrefix = {arXiv},
       eprint = {astro-ph/9807320},
 primaryClass = {astro-ph},
       adsurl = {https://ui.adsabs.harvard.edu/abs/1999MNRAS.307..162S}
}

@ARTICLE{barnes2016,
       author = {{Barnes}, Joshua E.},
        title = "{Transformations of galaxies - III. Encounter dynamics and tidal response as functions of galaxy structure}",
      journal = {\mnras},
         year = 2016,
        month = jan,
       volume = {455},
       number = {2},
        pages = {1957-1980},
          doi = {10.1093/mnras/stv2381},
archivePrefix = {arXiv},
       eprint = {1510.03653},
 primaryClass = {astro-ph.GA},
       adsurl = {https://ui.adsabs.harvard.edu/abs/2016MNRAS.455.1957B}
}

@ARTICLE{yamada2023,
       author = {{Yamada}, Satoshi and {Ueda}, Yoshihiro and {Herrera-Endoqui}, Mart{\'\i}n and {Toba}, Yoshiki and {Miyaji}, Takamitsu and {Ogawa}, Shoji and {Uematsu}, Ryosuke and {Tanimoto}, Atsushi and {Imanishi}, Masatoshi and {Ricci}, Claudio},
        title = "{Hard X-Ray to Radio Multiwavelength SED Analysis of Local U/LIRGs in the GOALS Sample with a Self-consistent AGN Model including a Polar-dust Component}",
      journal = {\apjs},
         year = 2023,
        month = apr,
       volume = {265},
       number = {2},
          eid = {37},
        pages = {37},
          doi = {10.3847/1538-4365/acb349},
archivePrefix = {arXiv},
       eprint = {2301.03613},
 primaryClass = {astro-ph.GA},
       adsurl = {https://ui.adsabs.harvard.edu/abs/2023ApJS..265...37Y}
}

@ARTICLE{abadi2003,
       author = {{Abadi}, Mario G. and {Navarro}, Julio F. and {Steinmetz}, Matthias and {Eke}, Vincent R.},
        title = "{Simulations of Galaxy Formation in a {\ensuremath{\Lambda}} Cold Dark Matter Universe. II. The Fine Structure of Simulated Galactic Disks}",
      journal = {\apj},
         year = 2003,
        month = nov,
       volume = {597},
       number = {1},
        pages = {21-34},
          doi = {10.1086/378316},
archivePrefix = {arXiv},
       eprint = {astro-ph/0212282},
 primaryClass = {astro-ph},
       adsurl = {https://ui.adsabs.harvard.edu/abs/2003ApJ...597...21A}
}

@ARTICLE{hopkins2008a,
       author = {{Hopkins}, Philip F. and {Cox}, Thomas J. and {Hernquist}, Lars},
        title = "{Dissipation and the Fundamental Plane: Observational Tests}",
      journal = {\apj},
         year = 2008,
        month = dec,
       volume = {689},
       number = {1},
        pages = {17-48},
          doi = {10.1086/592105},
archivePrefix = {arXiv},
       eprint = {0806.3974},
 primaryClass = {astro-ph},
       adsurl = {https://ui.adsabs.harvard.edu/abs/2008ApJ...689...17H}
}

@ARTICLE{wagner2012,
       author = {{Wagner}, A.~Y. and {Bicknell}, G.~V. and {Umemura}, M.},
        title = "{Driving Outflows with Relativistic Jets and the Dependence of Active Galactic Nucleus Feedback Efficiency on Interstellar Medium Inhomogeneity}",
      journal = {\apj},
         year = 2012,
        month = oct,
       volume = {757},
       number = {2},
          eid = {136},
        pages = {136},
          doi = {10.1088/0004-637X/757/2/136},
archivePrefix = {arXiv},
       eprint = {1205.0542},
 primaryClass = {astro-ph.CO},
       adsurl = {https://ui.adsabs.harvard.edu/abs/2012ApJ...757..136W}
}

@ARTICLE{silk2013,
       author = {{Silk}, Joseph},
        title = "{Unleashing Positive Feedback: Linking the Rates of Star Formation, Supermassive Black Hole Accretion, and Outflows in Distant Galaxies}",
      journal = {\apj},
         year = 2013,
        month = aug,
       volume = {772},
       number = {2},
          eid = {112},
        pages = {112},
          doi = {10.1088/0004-637X/772/2/112},
archivePrefix = {arXiv},
       eprint = {1305.5840},
 primaryClass = {astro-ph.CO},
       adsurl = {https://ui.adsabs.harvard.edu/abs/2013ApJ...772..112S}
}

@ARTICLE{shin2019,
       author = {{Shin}, Jaejin and {Woo}, Jong-Hak and {Chung}, Aeree and {Baek}, Junhyun and {Cho}, Kyuhyoun and {Kang}, Daeun and {Bae}, Hyun-Jin},
        title = "{Positive and Negative Feedback of AGN Outflows in NGC 5728}",
      journal = {\apj},
         year = 2019,
        month = aug,
       volume = {881},
       number = {2},
          eid = {147},
        pages = {147},
          doi = {10.3847/1538-4357/ab2e72},
archivePrefix = {arXiv},
       eprint = {1907.00982},
 primaryClass = {astro-ph.GA},
       adsurl = {https://ui.adsabs.harvard.edu/abs/2019ApJ...881..147S}
}

@ARTICLE{lammers2023,
       author = {{Lammers}, Caleb and {Iyer}, Kartheik G. and {Ibarra-Medel}, Hector and {Pacifici}, Camilla and {S{\'a}nchez}, Sebasti{\'a}n F. and {Tacchella}, Sandro and {Woo}, Joanna},
        title = "{Active Galactic Nuclei Feedback in SDSS-IV MaNGA: AGNs Have Suppressed Central Star Formation Rates}",
      journal = {\apj},
         year = 2023,
        month = aug,
       volume = {953},
       number = {1},
          eid = {26},
        pages = {26},
          doi = {10.3847/1538-4357/acdd57},
archivePrefix = {arXiv},
       eprint = {2212.00762},
 primaryClass = {astro-ph.GA},
       adsurl = {https://ui.adsabs.harvard.edu/abs/2023ApJ...953...26L}
}

@ARTICLE{king2015,
       author = {{King}, Andrew and {Pounds}, Ken},
        title = "{Powerful Outflows and Feedback from Active Galactic Nuclei}",
      journal = {\araa},
         year = 2015,
        month = aug,
       volume = {53},
        pages = {115-154},
          doi = {10.1146/annurev-astro-082214-122316},
archivePrefix = {arXiv},
       eprint = {1503.05206},
 primaryClass = {astro-ph.GA},
       adsurl = {https://ui.adsabs.harvard.edu/abs/2015ARA&A..53..115K}
}

@ARTICLE{fabian2012,
       author = {{Fabian}, A.~C.},
        title = "{Observational Evidence of Active Galactic Nuclei Feedback}",
      journal = {\araa},
         year = 2012,
        month = sep,
       volume = {50},
        pages = {455-489},
          doi = {10.1146/annurev-astro-081811-125521},
archivePrefix = {arXiv},
       eprint = {1204.4114},
 primaryClass = {astro-ph.CO},
       adsurl = {https://ui.adsabs.harvard.edu/abs/2012ARA&A..50..455F}
}

@ARTICLE{silk1998,
       author = {{Silk}, Joseph and {Rees}, Martin J.},
        title = "{Quasars and galaxy formation}",
      journal = {\aap},
         year = 1998,
        month = mar,
       volume = {331},
        pages = {L1-L4},
          doi = {10.48550/arXiv.astro-ph/9801013},
archivePrefix = {arXiv},
       eprint = {astro-ph/9801013},
 primaryClass = {astro-ph},
       adsurl = {https://ui.adsabs.harvard.edu/abs/1998A&A...331L...1S}
}

@ARTICLE{matteo2005,
       author = {{Di Matteo}, Tiziana and {Springel}, Volker and {Hernquist}, Lars},
        title = "{Energy input from quasars regulates the growth and activity of black holes and their host galaxies}",
      journal = {\nat},
         year = 2005,
        month = feb,
       volume = {433},
       number = {7026},
        pages = {604-607},
          doi = {10.1038/nature03335},
archivePrefix = {arXiv},
       eprint = {astro-ph/0502199},
 primaryClass = {astro-ph},
       adsurl = {https://ui.adsabs.harvard.edu/abs/2005Natur.433..604D}
}

@ARTICLE{ferrarese2000,
       author = {{Ferrarese}, Laura and {Merritt}, David},
        title = "{A Fundamental Relation between Supermassive Black Holes and Their Host Galaxies}",
      journal = {\apjl},
         year = 2000,
        month = aug,
       volume = {539},
       number = {1},
        pages = {L9-L12},
          doi = {10.1086/312838},
archivePrefix = {arXiv},
       eprint = {astro-ph/0006053},
 primaryClass = {astro-ph},
       adsurl = {https://ui.adsabs.harvard.edu/abs/2000ApJ...539L...9F}
}

@ARTICLE{sanders1988,
       author = {{Sanders}, D.~B. and {Soifer}, B.~T. and {Elias}, J.~H. and {Neugebauer}, G. and {Matthews}, K.},
        title = "{Warm Ultraluminous Galaxies in the IRAS Survey: The Transition from Galaxy to Quasar?}",
      journal = {\apjl},
         year = 1988,
        month = may,
       volume = {328},
        pages = {L35},
          doi = {10.1086/185155},
       adsurl = {https://ui.adsabs.harvard.edu/abs/1988ApJ...328L..35S}
}

@ARTICLE{toomre1972,
       author = {{Toomre}, Alar and {Toomre}, Juri},
        title = "{Galactic Bridges and Tails}",
      journal = {\apj},
         year = 1972,
        month = dec,
       volume = {178},
        pages = {623-666},
          doi = {10.1086/151823},
       adsurl = {https://ui.adsabs.harvard.edu/abs/1972ApJ...178..623T}
}

@ARTICLE{hopkins2009,
       author = {{Hopkins}, Philip F. and {Murray}, Norman and {Thompson}, Todd A.},
        title = "{The small scatter in BH-host correlations and the case for self-regulated BH growth}",
      journal = {\mnras},
         year = 2009,
        month = sep,
       volume = {398},
       number = {1},
        pages = {303-311},
          doi = {10.1111/j.1365-2966.2009.15132.x},
archivePrefix = {arXiv},
       eprint = {0903.3949},
 primaryClass = {astro-ph.CO},
       adsurl = {https://scixplorer.org/abs/2009MNRAS.398..303H}
}

@ARTICLE{kormendy2009,
       author = {{Kormendy}, John and {Bender}, Ralf},
        title = "{Correlations between Supermassive Black Holes, Velocity Dispersions, and Mass Deficits in Elliptical Galaxies with Cores}",
      journal = {\apjl},
         year = 2009,
        month = feb,
       volume = {691},
       number = {2},
        pages = {L142-L146},
          doi = {10.1088/0004-637X/691/2/L142},
archivePrefix = {arXiv},
       eprint = {0901.3778},
 primaryClass = {astro-ph.GA},
       adsurl = {https://ui.adsabs.harvard.edu/abs/2009ApJ...691L.142K}
}

@ARTICLE{kawakatu2020,
       author = {{Kawakatu}, Nozomu and {Wada}, Keiichi and {Ichikawa}, Kohei},
        title = "{Obscuring Fraction of Active Galactic Nuclei Implied by Supernova and Radiative Feedbacks}",
      journal = {\apj},
         year = 2020,
        month = feb,
       volume = {889},
       number = {2},
          eid = {84},
        pages = {84},
          doi = {10.3847/1538-4357/ab5f60},
archivePrefix = {arXiv},
       eprint = {1912.02408},
 primaryClass = {astro-ph.GA},
       adsurl = {https://ui.adsabs.harvard.edu/abs/2020ApJ...889...84K}
}

@ARTICLE{yutani2025,
       author = {{Yutani}, Naomichi and {Kawakatu}, Nozomu and {Saitoh}, Takayuki and {Wada}, Keiichi},
        title = "{Dynamical Mechanism of Episodic Gas Accretion to the Central Region of Spiral Galaxies}",
      journal = {\apj},
         year = 2025,
        month = nov,
       volume = {993},
       number = {1},
          eid = {98},
        pages = {98},
          doi = {10.3847/1538-4357/ae0937},
archivePrefix = {arXiv},
       eprint = {2509.14487},
 primaryClass = {astro-ph.GA},
       adsurl = {https://scixplorer.org/abs/2025ApJ...993...98Y}
}

@ARTICLE{kawakatu2008,
       author = {{Kawakatu}, Nozomu and {Wada}, Keiichi},
        title = "{Coevolution of Supermassive Black Holes and Circumnuclear Disks}",
      journal = {\apj},
         year = 2008,
        month = jul,
       volume = {681},
       number = {1},
        pages = {73-83},
          doi = {10.1086/588574},
archivePrefix = {arXiv},
       eprint = {0803.2271},
 primaryClass = {astro-ph},
       adsurl = {https://ui.adsabs.harvard.edu/abs/2008ApJ...681...73K}
}

@ARTICLE{khochfar2006,
       author = {{Khochfar}, S. and {Burkert}, A.},
        title = "{Orbital parameters of merging dark matter halos}",
      journal = {\aap},
         year = 2006,
        month = jan,
       volume = {445},
       number = {2},
        pages = {403-412},
          doi = {10.1051/0004-6361:20053241},
archivePrefix = {arXiv},
       eprint = {astro-ph/0309611},
 primaryClass = {astro-ph},
       adsurl = {https://ui.adsabs.harvard.edu/abs/2006A&A...445..403K}
}

@ARTICLE{gadotti2009,
       author = {{Gadotti}, Dimitri A.},
        title = "{Structural properties of pseudo-bulges, classical bulges and elliptical galaxies: a Sloan Digital Sky Survey perspective}",
      journal = {\mnras},
         year = 2009,
        month = mar,
       volume = {393},
       number = {4},
        pages = {1531-1552},
          doi = {10.1111/j.1365-2966.2008.14257.x},
archivePrefix = {arXiv},
       eprint = {0810.1953},
 primaryClass = {astro-ph},
       adsurl = {https://ui.adsabs.harvard.edu/abs/2009MNRAS.393.1531G}
}

@ARTICLE{fioc1999,
	author = {{Fioc}, Michel and {Rocca-Volmerange}, Brigitte},
	title = "{PEGASE.2, a metallicity-consistent spectral evolution model of galaxies: the documentation and the code}",
    journal = {arXiv e-prints, astro-ph/9912179},
	year = 1999,
	month = dec,
	doi = {10.48550/arXiv.astro-ph/9912179},
	archivePrefix = {arXiv},
	eprint = {astro-ph/9912179},
	primaryClass = {astro-ph},
	adsurl = {https://ui.adsabs.harvard.edu/abs/1999astro.ph.12179F}
}

@ARTICLE{nomoto2013,
	author = {{Nomoto}, Ken'ichi and {Kobayashi}, Chiaki and {Tominaga}, Nozomu},
	title = "{Nucleosynthesis in Stars and the Chemical Enrichment of Galaxies}",
	journal = {\araa},
	year = 2013,
	month = aug,
	volume = {51},
	number = {1},
	pages = {457-509},
	doi = {10.1146/annurev-astro-082812-140956},
	adsurl = {https://ui.adsabs.harvard.edu/abs/2013ARA&A..51..457N}
}

@ARTICLE{sugimoto1990,
	author = {{Sugimoto}, Daiichiro and {Chikada}, Yoshihiro and {Makino}, Junichiro and {Ito}, Tomoyoshi and {Ebisuzaki}, Toshikazu and {Umemura}, Masayuki},
	title = "{A special-purpose computer for gravitational many-body problems}",
	journal = {\nat},
	year = 1990,
	month = may,
	volume = {345},
	number = {6270},
	pages = {33-35},
	doi = {10.1038/345033a0},
	adsurl = {https://ui.adsabs.harvard.edu/abs/1990Natur.345...33S}
}

@ARTICLE{makino2004,
	author = {{Makino}, Junichiro},
	title = "{A Fast Parallel Treecode with GRAPE}",
	journal = {\pasj},
	year = 2004,
	month = jun,
	volume = {56},
	pages = {521-531},
	doi = {10.1093/pasj/56.3.521},
	adsurl = {https://ui.adsabs.harvard.edu/abs/2004PASJ...56..521M}
}

@ARTICLE{hopkins2018,
	author = {{Hopkins}, Philip F. and {Wetzel}, Andrew and {Kere{\v{s}}}, Du{\v{s}}an and {Faucher-Gigu{\`e}re}, Claude-Andr{\'e} and {Quataert}, Eliot and {Boylan-Kolchin}, Michael and {Murray}, Norman and {Hayward}, Christopher C. and {El-Badry}, Kareem},
	title = "{How to model supernovae in simulations of star and galaxy formation}",
	journal = {\mnras},
	year = 2018,
	month = jun,
	volume = {477},
	number = {2},
	pages = {1578-1603},
	doi = {10.1093/mnras/sty674},
	archivePrefix = {arXiv},
	eprint = {1707.07010},
	primaryClass = {astro-ph.GA},
	adsurl = {https://ui.adsabs.harvard.edu/abs/2018MNRAS.477.1578H}
}

@ARTICLE{saitoh2017,
	author = {{Saitoh}, Takayuki R.},
	title = "{Chemical Evolution Library for Galaxy Formation Simulation}",
	journal = {\aj},
	year = 2017,
	month = feb,
	volume = {153},
	number = {2},
	eid = {85},
	pages = {85},
	doi = {10.3847/1538-3881/153/2/85},
	archivePrefix = {arXiv},
	eprint = {1612.02260},
	primaryClass = {astro-ph.IM},
	adsurl = {https://ui.adsabs.harvard.edu/abs/2017AJ....153...85S}
}

@ARTICLE{zhu2017,
	author = {{Zhu}, Qirong and {Smith}, Britton and {Hernquist}, Lars},
	title = "{Gas cooling in hydrodynamic simulations with an exact time integration scheme}",
	journal = {\mnras},
	year = 2017,
	month = sep,
	volume = {470},
	number = {1},
	pages = {1017-1025},
	doi = {10.1093/mnras/stx1346},
	archivePrefix = {arXiv},
	eprint = {1706.00030},
	primaryClass = {astro-ph.GA},
	adsurl = {https://ui.adsabs.harvard.edu/abs/2017MNRAS.470.1017Z}
}

@ARTICLE{mihos1996,
	author = {{Mihos}, J. Christopher and {Hernquist}, Lars},
	title = "{Gasdynamics and Starbursts in Major Mergers}",
	journal = {\apj},
	year = 1996,
	month = jun,
	volume = {464},
	pages = {641},
	doi = {10.1086/177353},
	archivePrefix = {arXiv},
	eprint = {astro-ph/9512099},
	primaryClass = {astro-ph},
	adsurl = {https://ui.adsabs.harvard.edu/abs/1996ApJ...464..641M}
}

@ARTICLE{mcconnell2013,
	author = {{McConnell}, Nicholas J. and {Ma}, Chung-Pei},
	title = "{Revisiting the Scaling Relations of Black Hole Masses and Host Galaxy Properties}",
	journal = {\apj},
	year = 2013,
	month = feb,
	volume = {764},
	number = {2},
	eid = {184},
	pages = {184},
	doi = {10.1088/0004-637X/764/2/184},
	archivePrefix = {arXiv},
	eprint = {1211.2816},
	primaryClass = {astro-ph.CO},
	adsurl = {https://ui.adsabs.harvard.edu/abs/2013ApJ...764..184M}
}

@ARTICLE{izumi2016,
	author = {{Izumi}, Takuma and {Kawakatu}, Nozomu and {Kohno}, Kotaro},
	title = "{Do Circumnuclear Dense Gas Disks Drive Mass Accretion onto Supermassive Black Holes?}",
	journal = {\apj},
	year = 2016,
	month = aug,
	volume = {827},
	number = {1},
	eid = {81},
	pages = {81},
	doi = {10.3847/0004-637X/827/1/81},
	archivePrefix = {arXiv},
	eprint = {1606.04115},
	primaryClass = {astro-ph.GA},
	adsurl = {https://ui.adsabs.harvard.edu/abs/2016ApJ...827...81I}
}

@ARTICLE{kormendy2013,
	author = {{Kormendy}, John and {Ho}, Luis C.},
	title = "{Coevolution (Or Not) of Supermassive Black Holes and Host Galaxies}",
	journal = {\araa},
	year = 2013,
	month = aug,
	volume = {51},
	number = {1},
	pages = {511-653},
	doi = {10.1146/annurev-astro-082708-101811},
	archivePrefix = {arXiv},
	eprint = {1304.7762},
	primaryClass = {astro-ph.CO},
	adsurl = {https://ui.adsabs.harvard.edu/abs/2013ARA&A..51..511K}
}

@ARTICLE{hopkins2010,
	author = {{Hopkins}, Philip F. and {Quataert}, Eliot},
	title = "{How do massive black holes get their gas?}",
	journal = {\mnras},
	year = 2010,
	month = sep,
	volume = {407},
	number = {3},
	pages = {1529-1564},
	doi = {10.1111/j.1365-2966.2010.17064.x},
	archivePrefix = {arXiv},
	eprint = {0912.3257},
	primaryClass = {astro-ph.CO},
	adsurl = {https://ui.adsabs.harvard.edu/abs/2010MNRAS.407.1529H}
}

@ARTICLE{saitoh2008,
	author = {{Saitoh}, Takayuki R. and {Daisaka}, Hiroshi and {Kokubo}, Eiichiro and {Makino}, Junichiro and {Okamoto}, Takashi and {Tomisaka}, Kohji and {Wada}, Keiichi and {Yoshida}, Naoki},
	title = "{Toward First-Principle Simulations of Galaxy Formation: I. How Should We Choose Star-Formation Criteria in High-Resolution Simulations of Disk Galaxies?}",
	journal = {\pasj},
	year = 2008,
	month = aug,
	volume = {60},
	number = {4},
	pages = {667-681},
	doi = {10.1093/pasj/60.4.667},
	archivePrefix = {arXiv},
	eprint = {0802.0961},
	primaryClass = {astro-ph},
	adsurl = {https://ui.adsabs.harvard.edu/abs/2008PASJ...60..667S}
}

@ARTICLE{saitoh2013,
	author = {{Saitoh}, Takayuki R. and {Makino}, Junichiro},
	title = "{A Density-independent Formulation of Smoothed Particle Hydrodynamics}",
	journal = {\apj},
	year = 2013,
	month = may,
	volume = {768},
	number = {1},
	eid = {44},
	pages = {44},
	doi = {10.1088/0004-637X/768/1/44},
	archivePrefix = {arXiv},
	eprint = {1202.4277},
	primaryClass = {astro-ph.CO},
	adsurl = {https://ui.adsabs.harvard.edu/abs/2013ApJ...768...44S}
}

@ARTICLE{vasiliev2019,
	author = {{Vasiliev}, Eugene},
	title = "{AGAMA: action-based galaxy modelling architecture}",
	journal = {\mnras},
	year = 2019,
	month = jan,
	volume = {482},
	number = {2},
	pages = {1525-1544},
	doi = {10.1093/mnras/sty2672},
	archivePrefix = {arXiv},
	eprint = {1802.08239},
	primaryClass = {astro-ph.GA},
	adsurl = {https://ui.adsabs.harvard.edu/abs/2019MNRAS.482.1525V}
}

@ARTICLE{tanikawa2013,
	author = {{Tanikawa}, Ataru and {Yoshikawa}, Kohji and {Nitadori}, Keigo and {Okamoto}, Takashi},
	title = "{Phantom-GRAPE: Numerical software library to accelerate collisionless N-body simulation with SIMD instruction set on x86 architecture}",
	journal = {\na},
	year = 2013,
	month = feb,
	volume = {19},
	pages = {74-88},
	doi = {10.1016/j.newast.2012.08.009},
	archivePrefix = {arXiv},
	eprint = {1203.4037},
	primaryClass = {astro-ph.IM},
	adsurl = {https://ui.adsabs.harvard.edu/abs/2013NewA...19...74T}
}

@ARTICLE{magorrian1998,
	author = {{Magorrian}, John and {Tremaine}, Scott and {Richstone}, Douglas and {Bender}, Ralf and {Bower}, Gary and {Dressler}, Alan and {Faber}, S.~M. and {Gebhardt}, Karl and {Green}, Richard and {Grillmair}, Carl and {Kormendy}, John and {Lauer}, Tod},
	title = "{The Demography of Massive Dark Objects in Galaxy Centers}",
	journal = {\aj},
	year = 1998,
	month = jun,
	volume = {115},
	number = {6},
	pages = {2285-2305},
	doi = {10.1086/300353},
	archivePrefix = {arXiv},
	eprint = {astro-ph/9708072},
	primaryClass = {astro-ph},
	adsurl = {https://ui.adsabs.harvard.edu/abs/1998AJ....115.2285M}
}

@ARTICLE{hopkins2012,
	author = {{Hopkins}, Philip F. and {Quataert}, Eliot and {Murray}, Norman},
	title = "{The structure of the interstellar medium of star-forming galaxies}",
	journal = {\mnras},
	year = 2012,
	month = apr,
	volume = {421},
	number = {4},
	pages = {3488-3521},
	doi = {10.1111/j.1365-2966.2012.20578.x},
	archivePrefix = {arXiv},
	eprint = {1110.4636},
	primaryClass = {astro-ph.CO},
	adsurl = {https://ui.adsabs.harvard.edu/abs/2012MNRAS.421.3488H}
}

@INPROCEEDINGS{baba2015,
	author = {{Baba}, Junichi and {Morokuma-Matsui}, Kana and {Saitoh}, Takayuki R.},
	title = "{The Structure and Kinematics of the ISM in Simulated Star-forming Galaxies}",
	booktitle = {Galaxies in 3D across the Universe},
	year = 2015,
	editor = {{Ziegler}, Bodo L. and {Combes}, Fran{\c{c}}oise and {Dannerbauer}, Helmut and {Verdugo}, Miguel},
	series = {IAU Symposium},
	volume = {309},
	month = feb,
	pages = {299},
	doi = {10.1017/S174392131400996X},
	adsurl = {https://ui.adsabs.harvard.edu/abs/2015IAUS..309..299B}
}

@ARTICLE{diemer2018,
	author = {{Diemer}, Benedikt},
	title = "{COLOSSUS: A Python Toolkit for Cosmology, Large-scale Structure, and Dark Matter Halos}",
	journal = {\apjs},
	year = 2018,
	month = dec,
	volume = {239},
	number = {2},
	eid = {35},
	pages = {35},
	doi = {10.3847/1538-4365/aaee8c},
	archivePrefix = {arXiv},
	eprint = {1712.04512},
	primaryClass = {astro-ph.CO},
	adsurl = {https://ui.adsabs.harvard.edu/abs/2018ApJS..239...35D}
}

@ARTICLE{yutani2022,
	author = {{Yutani}, Naomichi and {Toba}, Yoshiki and {Baba}, Shunsuke and {Wada}, Keiichi},
	title = "{Origin and Evolution of Dust-obscured Galaxies in Galaxy Mergers}",
	journal = {\apj},
	year = 2022,
	month = sep,
	volume = {936},
	number = {2},
	eid = {118},
	pages = {118},
	doi = {10.3847/1538-4357/ac87a2},
	archivePrefix = {arXiv},
	eprint = {2205.00567},
	primaryClass = {astro-ph.GA},
	adsurl = {https://ui.adsabs.harvard.edu/abs/2022ApJ...936..118Y}
}

@ARTICLE{kawaguchi2020,
	author = {{Kawaguchi}, Takeru and {Yutani}, Naomichi and {Wada}, Keiichi},
	title = "{Mass Accretion toward Black Holes in the Final Phase of Galaxy Mergers}",
	journal = {\apj},
	year = 2020,
	month = feb,
	volume = {890},
	number = {2},
	eid = {125},
	pages = {125},
	doi = {10.3847/1538-4357/ab655a},
	archivePrefix = {arXiv},
	eprint = {1912.10621},
	primaryClass = {astro-ph.GA},
	adsurl = {https://ui.adsabs.harvard.edu/abs/2020ApJ...890..125K}
}

@ARTICLE{hopkins2008b,
	author = {{Hopkins}, Philip F. and {Hernquist}, Lars and {Cox}, Thomas J. and {Kere{\v{s}}}, Du{\v{s}}an},
	title = "{A Cosmological Framework for the Co-Evolution of Quasars, Supermassive Black Holes, and Elliptical Galaxies. I. Galaxy Mergers and Quasar Activity}",
	journal = {\apjs},
	year = 2008,
	month = apr,
	volume = {175},
	number = {2},
	pages = {356-389},
	doi = {10.1086/524362},
	archivePrefix = {arXiv},
	eprint = {0706.1243},
	primaryClass = {astro-ph},
	adsurl = {https://ui.adsabs.harvard.edu/abs/2008ApJS..175..356H}
}

@ARTICLE{marconi2003,
	author = {{Marconi}, Alessandro and {Hunt}, Leslie K.},
	title = "{The Relation between Black Hole Mass, Bulge Mass, and Near-Infrared Luminosity}",
	journal = {\apjl},
	year = 2003,
	month = may,
	volume = {589},
	number = {1},
	pages = {L21-L24},
	doi = {10.1086/375804},
	archivePrefix = {arXiv},
	eprint = {astro-ph/0304274},
	primaryClass = {astro-ph},
	adsurl = {https://ui.adsabs.harvard.edu/abs/2003ApJ...589L..21M}
}

@ARTICLE{saitoh2009,
	author = {{Saitoh}, Takayuki R. and {Daisaka}, Hiroshi and {Kokubo}, Eiichiro and {Makino}, Junichiro and {Okamoto}, Takashi and {Tomisaka}, Kohji and {Wada}, Keiichi and {Yoshida}, Naoki},
	title = "{Toward First-Principle Simulations of Galaxy Formation: II. Shock-Induced Starburst at a Collision Interface during the First Encounter of Interacting Galaxies}",
	journal = {\pasj},
	year = 2009,
	month = jun,
	volume = {61},
	pages = {481},
	doi = {10.1093/pasj/61.3.481},
	archivePrefix = {arXiv},
	eprint = {0805.0167},
	primaryClass = {astro-ph},
	adsurl = {https://ui.adsabs.harvard.edu/abs/2009PASJ...61..481S}
}

@ARTICLE{salpeter1955,
	author = {{Salpeter}, Edwin E.},
	title = "{The Luminosity Function and Stellar Evolution.}",
	journal = {\apj},
	year = 1955,
	month = jan,
	volume = {121},
	pages = {161},
	doi = {10.1086/145971},
	adsurl = {https://ui.adsabs.harvard.edu/abs/1955ApJ...121..161S}
}
\bibliographystyle{aasjournal}



\end{document}